%% file: main.tex
\RequirePackage{siunitx} 
\RequirePackage{tikz}
\let\origunskip\unskip \def\unskip{\ifvmode\else\origunskip\fi}
\usetikzlibrary{arrows.meta, decorations.pathreplacing, patterns}
\let\unskip\origunskip
\makeatletter\let\ARRstartpbox\@startpbox \let\ARRendpbox\@endpbox\makeatother
\documentclass{EJAM}
\makeatletter\let\@startpbox\ARRstartpbox \let\@endpbox\ARRendpbox\makeatother
\usepackage{epstopdf}

\usepackage{upgreek}
\newcommand{\cell}[1]{{\renewcommand{\arraystretch}{1}\begin{tabular}[c]{@{}l@{}}#1\end{tabular}}}
\usepackage{physics}

\let\biblabelsep\relax \let\bibparsep\relax
\usepackage[backend=biber,
natbib=true,
style=phys,
sorting=nyt,          
biblabel=brackets,
articletitle=true,
giveninits=true,
abbreviate=false,
doi=false, url=false, isbn=false,
block=space,
]{biblatex}
\usepackage{cleveref}
\bibliography{references.bib}

\DeclareMathOperator\erfc{erfc}
\begin{document}

\jnlDoiYr{2026}
\doival{10.1017/xxxxx}

\lefttitle{M. A. Diakiewicz {\it et al.}}
\righttitle{European Journal of Applied Mathematics}

\papertitle{RESEARCH ARTICLE}

\title{Asymptotic Analysis of a Finite-Sized Stefan Problem with Kinetic Undercooling: Performance Metrics for Latent Heat Thermal Energy Storage}

\author{Maksymilian A. Diakiewicz, Ferran Brosa Planella, Ellen K. Luckins}

\affil{Mathematics Institute, University of Warwick, Coventry, CV4 7AL, United Kingdom\\
       Email: \href{Maks.Diakiewicz@warwick.ac.uk}{Maks.Diakiewicz@warwick.ac.uk}}

\received{XX XX XXXX}\revised{XX XX XXXX}\accepted{XX XX XXXX}

\begin{abstract}
    Supercooling of phase change materials (PCMs) in latent heat thermal energy storage (LHTES) occurs when the liquid
    phase of a PCM is cooled below its melting temperature, resulting in a metastable thermodynamic state. This can heavily disrupt the discharge cycle
    of LHTES, leading to unpredictable power spikes and discharge times. The physics of phase change and supercooling are typically modelled by kinetically undercooled 
    Stefan problems, but many analytical studies consider systems too idealised for LHTES relevance, such as infinite domains, and do not study relevant metrics. 
    On the other hand, typical LHTES modelling rarely explores the parameter space as a whole. We investigate an idealised one-dimensional LHTES device and explore how kinetic undercooling
    affects application-relevant metrics. We perform an asymptotic analysis in key model parameters, namely the 
    Stefan number and kinetic parameter, and verify our results numerically. We show quantitatively how the time to freeze, average power output and efficiency depend on the supercooling and kinetic strength.
    When supercooling is weak, the power of a weak kinetic system is limited by the kinetic parameter, but the power of a strong kinetic system is limited by the ratio of thermal conductivities of both phases.
    As the supercooling increases, a peak in the power is observed. 
\end{abstract}


\begin{msc}
{\it Primary} - 80A22;
{\it Secondary} - 80M35, 80M20
\end{msc}

\maketitle

\section{Introduction}

Phase change materials (PCMs) absorb and release thermal energy while melting and solidifying respectively \cite{choureReviewHeatTransfer2023,zhaoResearchProgressNucleation2020}.
Materials which offer high energy density \cite{zhaoResearchProgressNucleation2020,brosaplanellaSimpleModelLatent2025,sunMeltingTemperatureEnthalpy2018} are ideal for latent heat thermal energy storage (LHTES) \cite{hekimogluReviewPhaseChange2022,degraciaNumericalSimulationPCM2017,sharmaLatentHeatStorage2005}.
LHTES devices are key in modern energy management where the supply of renewable energy sources does not align with the demand. While many of these devices have found applications in buildings \cite{nazirRecentDevelopmentsPhase2019}, solar energy stores \cite{sharmaLatentHeatStorage2005} and waste heat management \cite{li_applications_2021},  some of these technologies 
are still in the research and development phase \cite{ThermalEnergyStorage}. 

Supercooling is a naturally occurring phenomenon in PCMs, where the liquid phase is cooled below its equilibrium temperature and remains liquid, which is a metastable thermodynamic state  \cite{shamseddineSupercoolingPhaseChange2022}. This can heavily disrupt the discharge cycle, as well as affect the PCM's storage capabilities in future cycles \cite{safariReviewSupercoolingPhase2017}.
Physically, this means that the latent energy in the PCM is not released when intended, which interferes with the desired application. Because the material is in a metastable state, it is difficult to predict when it will nucleate, and therefore when it releases the latent energy. This consequently leads to the issue that the rate at which energy is released is much higher than during typical discharge, which is difficult to predict itself. 
This is undesirable as, in most LHTES applications, a low sustained power output is required. In practice, supercooling may be mitigated by the addition of nucleating agents \cite{lanePhaseChangeMaterials1992} and microencapsulations \cite{zahir_supercooling_2019}, though these do not completely remove it. 

Supercooling in LHTES has been modelled in several works and while they capture the specific experiments well \cite{shamseddineSupercoolingPhaseChange2022,uzanNovelMultidimensionalModel2017,bedecarratsStudyPhaseChange2009,waserModelingSolidificationIncluding2020,davinSupercoolingPhaseChange2020,guntherModelingSubcoolingSolidification2007}, they typically do not 
provide a picture of the full parameter space. On the other hand, the underlying physics of phase change is commonly modelled by a Stefan problem, where many of the analyses are either mathematically inaccessible or the model setup is too idealised for physical relevance.
In this work, we aim to bridge the gap between application-driven LHTES simulations, and the mathematical theory of supercooled Stefan problems.

The key to supercooled Stefan problems, is the kinetic undercooling condition which is a constitutive law between the rate of solidification and the amount of supercooling \cite{PerspectivesFluidDynamics2000}, which we will discuss in more detail in the next section.
It is necessary both as a physical mechanism and a mathematical regularisation \cite{kingRegularizationKineticUndercooling2005,PerspectivesFluidDynamics2000}. Many works in the literature consider a semi-infinite domain \cite{evansAsymptoticResultsStefan2000,myersOnephaseReductionStefan2015,charachPlanarSolidificationUndercooled1993}
which simplifies the analysis, but removes the kinetic parameter dependence by removing its associated length scale. Additionally, a lot of the work focuses on one-phase reductions \cite{fontOnedimensionalSolidificationSupercooled2013,myersOnephaseReductionStefan2015,myersEnergyConservationOnephase2012}.
A two-phased, finite sized and kinetically undercooled problem has been studied asymptotically recently \cite{kyselicaRecalescenceDynamicsSolidification2020}, with fixed temperature boundary conditions at both ends of the domain. In this work, we asymptotically analyse a domain similar to \cite{kyselicaRecalescenceDynamicsSolidification2020}, but we include the finite domain from the start of the analysis, and we identify and summarise five asymptotic regimes,
each distinguished by asymptotic values of the Stefan number and the kinetic parameter. Although our geometry is highly idealised from a LHTES perspective, it allows us to understand how supercooling and kinetic effects may affect important metrics, such as energy released, power and freezing time.  

The remainder of this work is organised as follows. In \Cref{sec:problem formulation} we present our problem, provide the nondimensionalisation and formulate the metrics in question. In \Cref{sec:asymptotic analysis} we present our asymptotic regime diagram and each following subsection is an asymptotic analysis with numerical verification of a specific case. 
In \Cref{sec:metrics} we summarise, compare and verify the useful metrics for the different asymptotic regimes and conclude our work in \Cref{sec:Conclusion}.
\section{Problem Formulation} \label{sec:problem formulation}
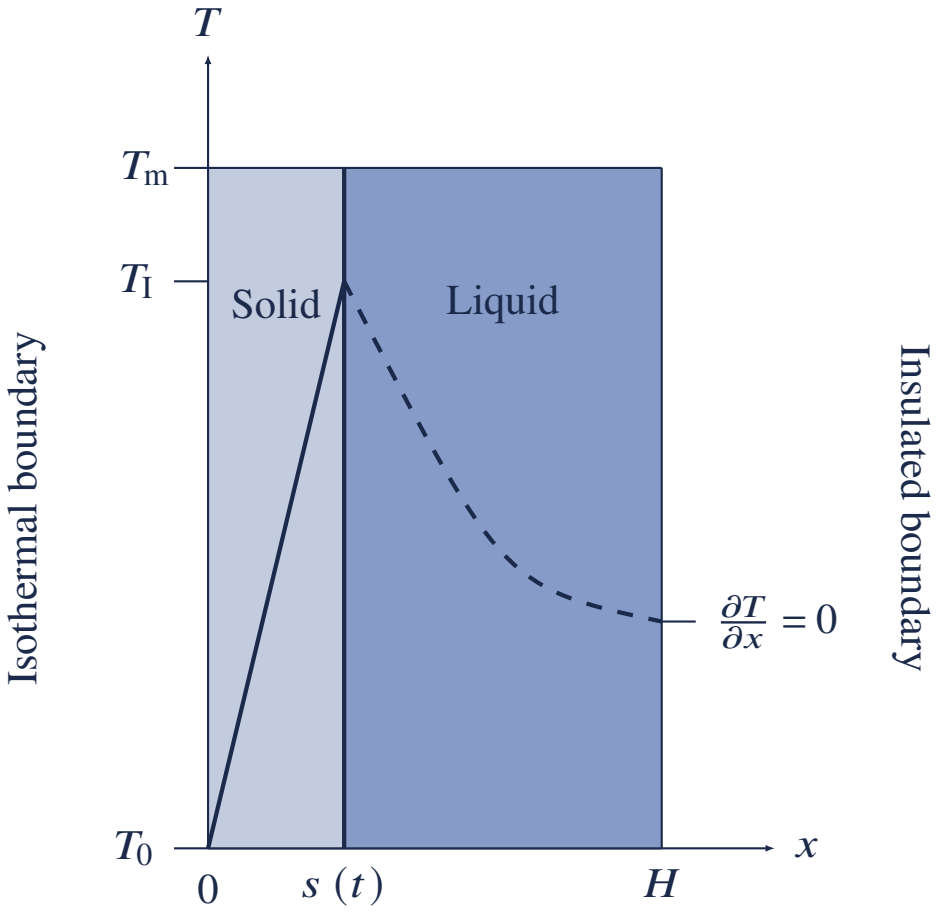
\begin{figure}[!htbp]
    \centering
    \input{figures/stefan_domain}
      \caption{The finite-sized undercooled Stefan problem. The system is initially fully liquid at an undercooled temperature of $T_0 < T_{\mathrm{m}}$, and its extent is $H$. We impose that at $x=0$, $T^\mathrm{s} =T_0$ and that there is no heat flux at $x = H$.}
    \label{fig:Stefan Problem Diagram}
\end{figure}
Figure \ref{fig:Stefan Problem Diagram} shows the geometry of the problem we are investigating. The domain extends from $x = 0$ to $x = H$ and is initially occupied by a fully undercooled liquid at some temperature $T_0$. 
The melting temperature is $T_{\mathrm{m}}$ such that $T_0< T_{\mathrm{m}}$. The melt then solidifies from the left to the right; the left boundary is kept at the supercooled temperature such that $\left. T \right|_{x=0} = T_0$, while the right boundary is an insulated wall with a zero flux condition such that $\left. \pdv{T}{x}\right|_{x=H} = 0$. The solid-liquid interface temperature, $T = T_{\mathrm{I}}(t)$ is located at $x=s(t)$, with corresponding
speed $\dot{s}(t)$. This is a highly simplified, LHTES-like system. In reality, the boundary at $x= 0$ would not be at a fixed temperature and instead it would need to account 
for the thermal interaction between the solid-phase and the heat-transfer fluid \cite{sarbuReviewHeatTransfer2019}.

In the classical Stefan problem approach, the interface temperature is treated as a constant and assumed to be always at the melting temperature $T_{\mathrm{m}}$ \cite{PhaseChangeProblems2012,PerspectivesFluidDynamics2000}. Provided that there are appropriate initial conditions for the variables $T^s,T^{\mathrm{l}}$ and $s$ and likewise boundary conditions at $x=0,H$, where the Stefan condition acts as a boundary condition for both heat equations,
the problem is well posed. However, physically, this approach is faulty because for undercooled systems with low latent energies, there is no physical mechanism for the phases to be at the melting temperature. This approach also indicates that the solidification speed is infinite at the beginning of the solidification process, independent of supercooling. Experimental evidence suggests a very close relationship between the solidification speed and the amount of supercooling, as well as its finiteness for a wide range of different materials, including organic \cite{riverosGrowthSalolCrystals1968,jinExperimentalStudiesGrowth1990,raadQuantitativeAnalysisFacet2026},  inorganic \cite{furukawaThreedimensionalPatternFormation1993,shibkovCrossoverDiffusionlimitedKineticslimited2005} and metallic \cite{basslerSolidificationVelocityPure2003,shibkovCrossoverDiffusionlimitedKineticslimited2005} materials. For kinetic crystal growth, the solidification rate depends on a thermal activation barrier, $ Q_{\mathrm{a}}$, that limits growth and a Gibbs free-energy difference $Q_{\mathrm{ls}}$ between the solid and liquid that drives the process, which is commonly taken to be $Q_{\mathrm{ls}} = L_{\mathrm{f}} (T_{\mathrm{m}} -T_{\mathrm{I}})/T_{\mathrm{m}}$, where $L_{\mathrm{f}}$ is the latent heat of fusion \cite{jacksonInterfaceKineticsCrystal2002,herlachCrystalGrowthKinetics2018}. Based on these arguments, the interface speed is related to its temperature as 
\begin{equation}
    \dot{s} = s_0\exp\left( -\frac{Q_{\mathrm{a}}}{k_{\mathrm{B}}T_{\mathrm{I}}}\right) \left[1- \exp\left(-\frac{Q_{\mathrm{ls}}}{k_{\mathrm{B}} T_{\mathrm{I}}}\right) \right],
\end{equation}
where $s_0$ is a parameter which takes into account the interatomic spacing, atomic vibration frequency, and atomic weight and $k_{\mathrm{B}}$ is the Boltzmann constant \cite{herlachCrystalGrowthKinetics2018}. This form has been widely successful, agreeing with experimental data \cite{jinExperimentalStudiesGrowth1990,raadQuantitativeAnalysisFacet2026,herlachCrystalGrowthKinetics2018} and molecular dynamics simulations \cite{jacksonInterfaceKineticsCrystal2002,kerracheMoleculardynamicsComputerSimulation2008}, across a wide range of supercoolings. By Taylor expanding for small supercoolings, we may use the linearised form
\begin{equation}
    \dot{s} = \mathcal{G} (T_{\mathrm{m}} - T_{\mathrm{I}}),
    \label{eqn:kinetic condition}
\end{equation}
where and $\mathcal{G}$ is the kinetic coefficient, which has been commonly used in Stefan problem literature \cite{fontOnedimensionalSolidificationSupercooled2013,myersEnergyConservationOnephase2012,kyselicaRecalescenceDynamicsSolidification2020,PerspectivesFluidDynamics2000,evansAsymptoticResultsStefan2000,fabbriNumericalSolutionPlaneFront1995,evansStefanProblemNonlinear2003,dewynneSurveySupercooledSteafan1992,macielSolidificationLongCylinder2026}. 
Therefore, the solidification speed is proportional to its supercooling. $\mathcal{G}$ incorporates several material parameters, while $T_{\mathrm{m}} - T_{\mathrm{I}}$ is an operating condition. Equation \eqref{eqn:kinetic condition},
relaxes the assumption of thermodynamic equilibrium at the interface, and the presence of finite kinetic effects lowers the interface temperature with respect to the melting temperature.


Assuming that the densities of the solid and liquid phases are equal and temperature independent, $\rho^{\mathrm{l}} = \rho^s = \rho$, fluid flow can be safely ignored \cite{myersStefanProblemVariable2020}. 
The problem is governed by heat conduction in both phases such that 
\begin{equation}
    \begin{aligned}
          \rho c_{p}^{\mathrm{s}} \frac{\partial T^{\mathrm{s}}}{\partial t} &= k^{\mathrm{s}} \frac{\partial^2 T^{\mathrm{s}}}{\partial x^2}, \qquad 0<x<s(t)\\ 
         \rho c_{p}^{\mathrm{l}} \frac{\partial T^{\mathrm{l}}}{\partial t} &= k^{\mathrm{l}} \frac{\partial^2 T^{\mathrm{l}}}{\partial x^2}, \qquad s(t)< x<H \\
    \end{aligned}
\end{equation}
where the superscripts $\mathrm{s,l}$ refer to the solid and liquid phases respectively, $c_p$ is the specific heat capacity at constant pressure and $k$ is the thermal conductivity. 
The evolution of the interface is governed by the thermal energy exchange between phases, known as the Stefan condition \cite{davisTheorySolidification2001a,myersOnephaseReductionStefan2015}, the aforementioned kinetic condition and 
temperature continuity such that

\begin{eqnarray}
    \left.
        \begin{aligned}
            \rho\left[ L_{\mathrm{f}} + \left( T_{\mathrm{I}}(t)-T_{\mathrm{m}}\right)(c^{\mathrm{l}}_p-c^{\mathrm{s}}_p)\right] \dot{s} &= 
         \left.k^{\mathrm{s}} \frac{ \partial T^{\mathrm{s}}}{\partial x}\right|_{x=s(t)} - \left.k^{\mathrm{l}} \frac{\partial T^{\mathrm{l}}}{\partial x}\right|_{x=s(t)},\\
        \dot{s} &= \mathcal{G} (T_{\mathrm{m}} - T_{\mathrm{I}}(t)) ,\\
            \left.T^{\mathrm{s}}\right|_{x=s(t)} &=\left.T^{\mathrm{l}}\right|_{x=s(t)} = T_{\mathrm{I}}(t)
    \end{aligned}
    \right\}
    \qquad \text{at } x = s(t).
\end{eqnarray}
The system is closed with boundary conditions as shown in \Cref{fig:Stefan Problem Diagram} with
\begin{equation}
    \begin{aligned}
        T^{\mathrm{s}} &= T_0  \qquad \text{at } x =  0\\
        \frac{\partial T^{\mathrm{l}}}{\partial x} &= 0  \qquad \text{at } x =  H,
    \end{aligned}
\end{equation}
and initial conditions such that 
\begin{equation}
    \left.
        \begin{aligned}
             s &= 0, \\
         T^{\mathrm{l}} &= T_0
        \end{aligned}
    \right\}
    \qquad \text{at } t =0. 
\end{equation}
\subsection{Non-Dimensionlisation}
We choose the characteristic length scale to be the domain size $ \ell_0 = H$, while we choose the timescale to be the heat conduction timescale which balances the heat equation in the liquid, $t_0 = H^2 \rho c_{p}^{\mathrm{l}}/k^{\mathrm{l}}$; on the other hand, the characteristic temperature scale is the initial supercooling, $\Delta T = T_{\mathrm{m}} - T_0$. By denoting the dimensionless quantities with hats, we choose
\begin{equation}
    \hat{x} = x/\ell_0; \qquad \hat{t} = t/t_0;\qquad \hat{T} = (T-T_{\mathrm{m}})/\Delta T. 
\end{equation}
Therefore, the system of equations becomes
\begin{equation}
    \begin{aligned}
          \frac{\partial \hat{T^{\mathrm{s}}}}{\partial \hat{t}} &= \frac{k}{c} \frac{\partial^2 \hat{T^{\mathrm{s}}}}{\partial \hat{x}^2}, \qquad 0 < \hat{x} <\hat{s}\\
           \frac{\partial \hat{T^{\mathrm{l}}}}{\partial \hat{t}} &= \frac{\partial^2 \hat{T^{\mathrm{l}}}}{\partial \hat{x}^2}, \qquad \hat{s} < \hat{x} <1
        \label{eqn:non-dimensionalised problem}
    \end{aligned}
\end{equation}
and at the interface 
\begin{equation}
    \left. 
        \begin{aligned}
         \left[ \frac{1}{\alpha}+ (1-c) \hat{T_{\mathrm{I}}}\right] \dot{\hat{s}} &=  \left.k \frac{ \partial \hat{T^{\mathrm{s}}}}{\partial \hat{x}}\right|_{\hat{x}=\hat{s}} - \left. \frac{\partial \hat{T^{\mathrm{l}}}}{\partial \hat{x}}\right|_{\hat{x}=\hat{s}},
        \\
         \dot{\hat{s}} &= - \alpha \gamma  \hat{T_{\mathrm{I}}}, \\
        \hat{T}^{\mathrm{s}} &= \hat{T}^{\mathrm{l}} = \hat{T}_I,
        \end{aligned}
    \right\}
    \qquad \text{at } \hat{x} = \hat{s},
    \label{eqn:interface conditions}
\end{equation}
and 
\begin{equation}
    \begin{aligned}
        \hat{T}^{\mathrm{s}} &= -1  \qquad \text{at } \hat{x} =  0\\
        \frac{\partial \hat{T}^{\mathrm{l}}}{\partial \hat{x}} &= 0  \qquad \text{at } \hat{x} =  1, \\
    \end{aligned}
    \label{eqn: BCs}
\end{equation}
with 
\begin{equation}
     \left.
        \begin{aligned}
            \hat{s} &= 0\\ 
            \hat{T}^{\mathrm{l}} &= -1 
        \end{aligned}    
         \right\} 
         \qquad \text{at } \hat{t} =0.
    \label{eqn: ICs}
\end{equation}
The parameters $k$ and $c$ are the respective ratios of solid to liquid values, i.e $k = k^{\mathrm{s}}/k^{\mathrm{l}}$ and $c = c_{p}^{\mathrm{s}}/c_{p}^{\mathrm{l}}$. For many materials, the heat capacities of both phases are
very similar. Therefore, throughout the rest of this work we set $c=1$ for simplicity. On the other hand, the solid phase typically has a much larger thermal conductivity than the liquid and for this reason we retain the dependence
on $k$, but we do not perform any asymptotic analysis on $k$. 

The most important dimensionless quantities here are the Stefan number $\alpha$ and the dimensionless kinetic coefficient $\gamma$, defined by
\begin{equation}
     \begin{aligned}
         \alpha &=\frac{\text{sensible heat}}{\text{latent heat}} =  \frac{c_{p}^{\mathrm{l}} \Delta T}{L_{\mathrm{f}}} , \\  
         \gamma &= \frac{\text{kinetic freezing rate}}{\text{conduction limited freezing rate}} =  \frac{\mathcal{G}}{k^{\mathrm{l}}/HL_{\mathrm{f}}\rho}.
     \end{aligned}   
\end{equation}
Our definition of the dimensionless kinetic coefficient differs from existing literature, where the specific heat is in the expression rather than the latent heat \cite{evansAsymptoticResultsStefan2000,kingRegularizationKineticUndercooling2005,backIncludingNonequilibriumInterface2014,fedorchenkoNonequilibriumSolidificationMolten2007,kyselicaRecalescenceDynamicsSolidification2020}.
Furthermore, $\gamma$ may be interpreted as the ratio of freezing rates from the two main effects \cite{fedorchenkoNonequilibriumSolidificationMolten2007}. Notably, the kinetic condition in $\eqref{eqn:interface conditions}$ contains the product $\alpha \gamma$, which is exactly the commonly used definition for the non-dimensional kinetic coefficient; this separation is critical for the analysis, which will become apparent later, and also allows us to separate the effects of supercooling and kinetics into the two parameters, $\alpha$ and $\gamma$.

\subsection{Useful Metrics}
Here, we define various metrics that we will use throughout this work. The time to freeze, denoted by $\hat{t}_f$ is the time at which all the liquid has solidified or, in other words, only the solid remains in the domain. Equivalently, it is when the interface reaches the point $\hat{x}=1$, meaning that 
\begin{equation}
    \hat{s}(\hat{t}_f) = 1.
    \label{eqn:freezing time definition}
\end{equation}
The total energy of the system, $\hat{E}(\hat{t})$ is defined by the integral of the internal energy density over the domain \cite{myersEnergyConservationOnephase2012}. Splitting the integration  for the solid and liquid parts separately,
\begin{equation}
    \hat{E}(\hat{t}) = \int_0^{\hat{s}} \hat{T}^{\mathrm{s}} \mathrm{d}\hat{x} + \int_{\hat{s}}^1 \hat{T^{\mathrm{l}}}  + \frac{1}{\alpha} \mathrm{d}\hat{x},
    \label{eqn:Dimensionless Energy}
\end{equation}
where $1/\alpha$ is the latent heat contribution to the energy.

Power is the rate of change of the energy of the system. However, our aim is to understand the useful power output, which is the energy \emph{leaving} the system, which we can define as 
\begin{equation}
        \hat{P} = \left.k \pdv{\hat{T^{\mathrm{s}}}}{\hat{x}}\right|_{x=0},
        \label{eqn:power definition}
\end{equation}
Equation \eqref{eqn:power definition} can also be obtained by direct differentiation of equation \eqref{eqn:Dimensionless Energy} \cite{myersEnergyConservationOnephase2012}. Therefore, the energy change during the freezing process, $\Delta \hat{E}$, may be written as 
\begin{equation}
    \Delta \hat{E} =  \int_0^{\hat{t}_f}\left.k \frac{ \partial \hat{T^{\mathrm{s}}}}{\partial \hat{x}}\right|_{\hat{x}=0} \mathrm{d}\hat{t}.
\end{equation}
Initially, the system is fully liquid, whilst at the end it is fully solid, meaning that we may write an alternative expression for the energy change using equation~\eqref{eqn:Dimensionless Energy} as
\begin{equation}
    \begin{aligned}
        \Delta \hat{E} &= \hat{E}(0) -\hat{E}(\hat{t}_f) \\
         &=\int_{0}^1 \left[\hat{T}^{\mathrm{l}}(\hat{x},\hat{t}=0) + \frac{1}{\alpha} \right] \mathrm{d}\hat{x} - \int_0^{1} \hat{T}^{\mathrm{s}}(\hat{x},\hat{t}=\hat{t}_f) \mathrm{d}\hat{x} \\
         &=\int_{0}^1 \left[-1 + \frac{1}{\alpha} \right] \mathrm{d}\hat{x} -\int_0^{1} \hat{T}^{\mathrm{s}}(\hat{x},\hat{t}=\hat{t}_f) \mathrm{d}\hat{x} \\
         &= -1 +\frac{1}{\alpha} - \int_0^{1} \hat{T}^{\mathrm{s}}(\hat{x},\hat{t}=\hat{t}_f) \mathrm{d}\hat{x}.
    \end{aligned}
    \label{eqn: final - initial energy}
\end{equation}
Combining these relations, 
\begin{equation}
    \Delta \hat{E} =  \int_0^{\hat{t}_f}\left.k \frac{ \partial \hat{T^{\mathrm{s}}}}{\partial \hat{x}}\right|_{\hat{x}=0} \mathrm{d}\hat{t} =   -1 +\frac{1}{\alpha} -\int_0^{1} \hat{T}^{\mathrm{s}}(\hat{x},\hat{t}=\hat{t}_f) \mathrm{d}\hat{x},
    \label{eqn:Dimensionless energy equation}
\end{equation}
which is very useful for model verification and computing the energy change of the system asymptotically in later sections.

While the power is a function of time and describes how quickly the system releases energy, the timescale over which this occurs may vary greatly. Taking this into account, we also define the average power as 
\begin{equation}
    \hat{\bar{P}}  = \frac{\Delta \hat{E}}{\hat{t}_f} 
    =\frac{1}{\hat{t}_f} \int_0 ^{\hat{t}_f} \hat{P} \mathrm{d}\hat{t}.
    \label{eqn:Average Power definition}
\end{equation}
Neither the average power nor the energy change does not capture how much useful energy is released during the process, relative to the maximum possible amount of extracted energy, 
which is why we introduce the efficiency $\eta$ as
\begin{equation}
    \eta = \frac{\hat{E}(0) - \hat{E}(\hat{t}_f)}{\hat{E}(0) - \hat{E}(\hat{t}_{\mathrm{ref}})},
\end{equation}
where $\hat{E}(\hat{t}_{\mathrm{ref}})$ is some reference energy state. A useful reference state, would be the energy of the system \emph{after} it has fully solidified and has released the remaining sensible heat. Therefore, the solid would occupy the entire domain at the supercooled temperature, meaning that
\begin{equation}
    \hat{E}(\hat{t}_{\mathrm{ref}}) =  \int_0^1-1  \mathrm{d}x = -1.
\end{equation}
Therefore, the efficiency can be written as 
\begin{equation}
    \eta = \alpha \Delta \hat{E}, 
    \label{eqn:efficiency definition}
\end{equation}
which may also be thought of as a normalised energy. While the efficiency involves both the solidification and the relaxation processes, we only study the former as the dynamics of the latter are not the scope of this work.
For simplicity, for the rest of this work we drop the hat notation and assume that everything is dimensionless, unless otherwise stated.

\begin{table}[htbp]
    \centering
    \caption{Dimensional parameters and typical values for water, sodium acetate trihydrate (SAT), xylitol and gallium. We take the densities and heat capacities to be that of the liquid phase. The values of the kinetic coefficient
    $\mathcal{G}$ have been given as order of magnitude estimates.}
    \begin{tabular*}{\textwidth}{@{\extracolsep{\fill}} l l l l l l l @{}}
         \toprule
         Parameter & Units & Water & SAT & Xylitol & Gallium \\
         \midrule
            $\rho^{\mathrm{l}}$            & \unit{kg.m^{-3}}        & 1000 \cite{shibkovCrossoverDiffusionlimitedKineticslimited2005}        &1280 \cite{wang_review_2021}            &1300 \cite{zhang_experimental_2017}       & 6000\cite{yao_liquid_2024}  \\
            $L_{\mathrm{f}}$             & \unit{kJ.kg^{-1}} & 333 \cite{shibkovCrossoverDiffusionlimitedKineticslimited2005}       & 280 \cite{sharmaLatentHeatStorage2005}& 263 \cite{zhang_experimental_2017}      & 80.1 \cite{yao_liquid_2024} \\
            $c_p^{\mathrm{l}}$& \unit{kJ.kg^{-1}.K^{-1}} & 4.18   \cite{shibkovCrossoverDiffusionlimitedKineticslimited2005} &3.0 \cite{wang_review_2021}             & 2.6 \cite{zhang_experimental_2017}       & 0.4 \cite{yao_liquid_2024} \\
            $k^{\mathrm{s}}$  & \unit{W.m^{-1}.K^{-1}}  & 2.25    \cite{kyselicaRecalescenceDynamicsSolidification2020}    &0.6\cite{wang_review_2021}              &1.30\cite{zhang_experimental_2017}        & 40.0 \cite{yao_liquid_2024}   \\
            $k^{\mathrm{l}}$  & \unit{W.m^{-1}.K^{-1}}  & 0.56 \cite{kyselicaRecalescenceDynamicsSolidification2020}       &0.39 \cite{wang_review_2021}            &0.4 \cite{zhang_experimental_2017}        & 30.0 \cite{yao_liquid_2024} \\
            $T_{\mathrm{m}}$             & \unit{K}                & 273 \cite{shibkovCrossoverDiffusionlimitedKineticslimited2005}        &331 \cite{sharmaLatentHeatStorage2005}  & 366 \cite{zhang_experimental_2017}       & 303 \cite{yao_liquid_2024}\\
            $\Delta T$        & \unit{K}                & 5.0 \cite{kyselicaRecalescenceDynamicsSolidification2020}        & 30 \cite{liu_experimental_2026}        & 20 \cite{zhang_experimental_2017}        & 30 \cite{yao_liquid_2024} \\
            $\mathcal{G}$     & \unit{m.s^{-1}.K^{-1}}  & $10^{-4}$ \cite{shibkovCrossoverDiffusionlimitedKineticslimited2005}& $10^{-4}$ \cite{liu_experimental_2026}                                             & $10^{-8}$ \cite{zhang_experimental_2017} & $10^{-3}$ \cite{yao_liquid_2024}   \\
         \bottomrule
    \end{tabular*}
    \label{tab:dimensional parameters}
\end{table}

\begin{table}[htbp]
    \centering
    \renewcommand{\arraystretch}{1.8}               
    \caption{Descriptions and typical dimensionless values of materials from table \Cref{tab:dimensional parameters}. We set $H = 10 \unit{cm}$ in each case.}
    \begin{tabular*}{\textwidth}{@{\extracolsep{\fill}} l c l cccc @{}}
         \toprule
         Parameter & Expression & Description &Water & SAT &Xylitol& Gallium\\
         \midrule
                $k$ & $\dfrac{k^{\mathrm{s}}}{k^{\mathrm{l}}}$& \cell{Ratio of solid to liquid \\thermal conductivity}& 4&1.5 & 3.25 & 1.3 \\
            $\alpha$ & $\dfrac{c_{p}^{\mathrm{l}} \Delta T}{L_{\mathrm{f}}} $ & \cell{Stefan number (sensible heat\\ relative to latent heat) }&0.06 &0.32 & 0.1977& 0.15 \\  
            $\gamma$ &  $\dfrac{\mathcal{G}}{k^{\mathrm{l}}/HL_{\mathrm{f}}\rho}$& \cell{Kinetic coefficient (kinetic \\ freezing rate relative to the \\conduction limited freezing \\rate)}&    $6 \times 10^{3} $& $9 \times 10^{3}$& $9 \times 10^{-1}$& $2 \times 10^{3}$  \\
         \bottomrule
    \end{tabular*}
    \label{tab:dimensionless parameters}
\end{table}
\subsection{Numerical Method}
To solve this system numerically, the domains of each phase are immobilised with the transformations $y= x/s$ and $z = \frac{1-x}{1-s}$ 
for the solid and liquid respectively. Therefore, \eqref{eqn:non-dimensionalised problem} transforms as
\begin{equation}
    \begin{aligned}
        \frac{\partial T^{\mathrm{s}}}{\partial t} &= \frac{k}{c} \left[\frac{1}{s^2}\frac{\partial^2 T^s}{\partial y^2} \right]+ \frac{y \dot{s}}{s}\frac{\partial T^s}{\partial y}, \qquad 0<y <1, \\
         \frac{\partial T^{\mathrm{l}}}{\partial t} &= \frac{1}{(1-s)^2}\frac{\partial^2 T^{\mathrm{l}}}{\partial z^2} - \frac{z \dot{s}}{1-s}\frac{\partial T^{\mathrm{l}}}{\partial z}, \qquad 0<z <1,
    \end{aligned}
\end{equation}
and similarly the Stefan condition in \eqref{eqn:interface conditions} transforms to
\begin{equation}
    \left[ \frac{1}{\alpha}+ (1-c) {T_{\mathrm{I}}}\right] \dot{{s}} =  \frac{k}{s}\left. \frac{ \partial {T^s}}{\partial y}\right|_{y=1} +\frac{1}{1-s} \left. \frac{\partial T^{\mathrm{l}}}{\partial z}\right|_{z=1}, \qquad y = z=1.
    \label{eqn:numerical stefan}
\end{equation}
We solve this system using a method of lines approach, using the $\mathit{solve} \_\mathit{ivp}$ method in SciPy \cite{virtanenSciPy10Fundamental2020}, and the LSODA solving scheme \cite{hindmarshLSODAOrdinaryDifferential2005}, which is very effective for stiff ODE problems.
All computations were performed on an Intel(R) Xeon(R) Gold 6230 CPU @ 2.10GHz. More details of our method can be found in \Cref{app:numerical detiails}.

\section{Asymptotic Analysis} \label{sec:asymptotic analysis}

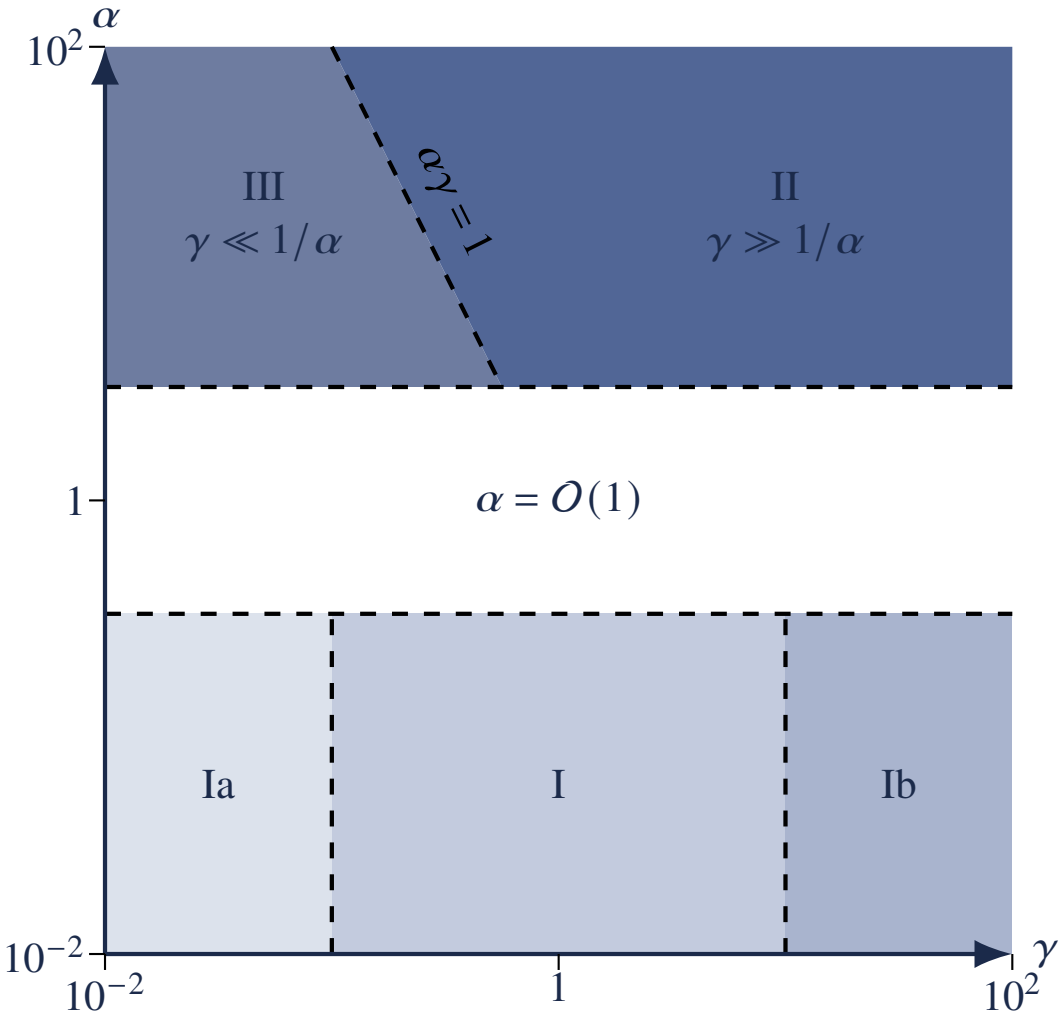
\begin{figure}
    \centering
    \input{figures/phase_diagram}
    \caption{Asymptotic regime diagram of the kinetically undercooled Stefan problem, in the $(\alpha,\gamma)$ plane, with $c=1$ and $k \sim \mathcal{O}(1)$. Case I is 
    $\alpha \ll 1$ with $\gamma \sim \mathcal{O}(1)$. Cases Ia and Ib are taken as sub-limits of Case I with $\gamma \ll 1$ and $\gamma \gg 1$ respectively. Case II is $\alpha \gg 1$ and $\alpha \gamma \gg 1$. Case III is 
    $\alpha \gg 1$ and $\alpha \gamma \ll 1$.}
    \label{fig:phase_diagram}
\end{figure}
In the following sections, we will explore several asymptotic limits of $\alpha$ and $\gamma$. Figure \ref{fig:phase_diagram}, distinguishes the limits into five 
relevant cases. Case I is $\alpha \ll 1$ and $\gamma \sim \mathcal{O}(1)$, with existing sub-limits given by cases Ia and Ib for $\gamma \ll 1$ and $\gamma \gg 1$ respectively. Case II  has $\alpha \gg 1$ and $\gamma \gg 1/\alpha$, while Case III has $\alpha \gg 1$ and $\gamma \ll 1/\alpha$.   All asymptotic results are verified numerically. 

Tables \ref{tab:dimensional parameters} and \ref{tab:dimensionless parameters} give typical values for some example PCMs, and the most physically relevant cases for LHTES are Cases I and Ib. However, it is possible to achieve all five cases under experimental conditions.

\subsection{Case I: Weak Supercooling \texorpdfstring{$\alpha \ll 1$}{alpha << 1}} \label{sec:small alpha}
\begin{figure}[htbp]
  \centering
    \includegraphics[width=\textwidth]{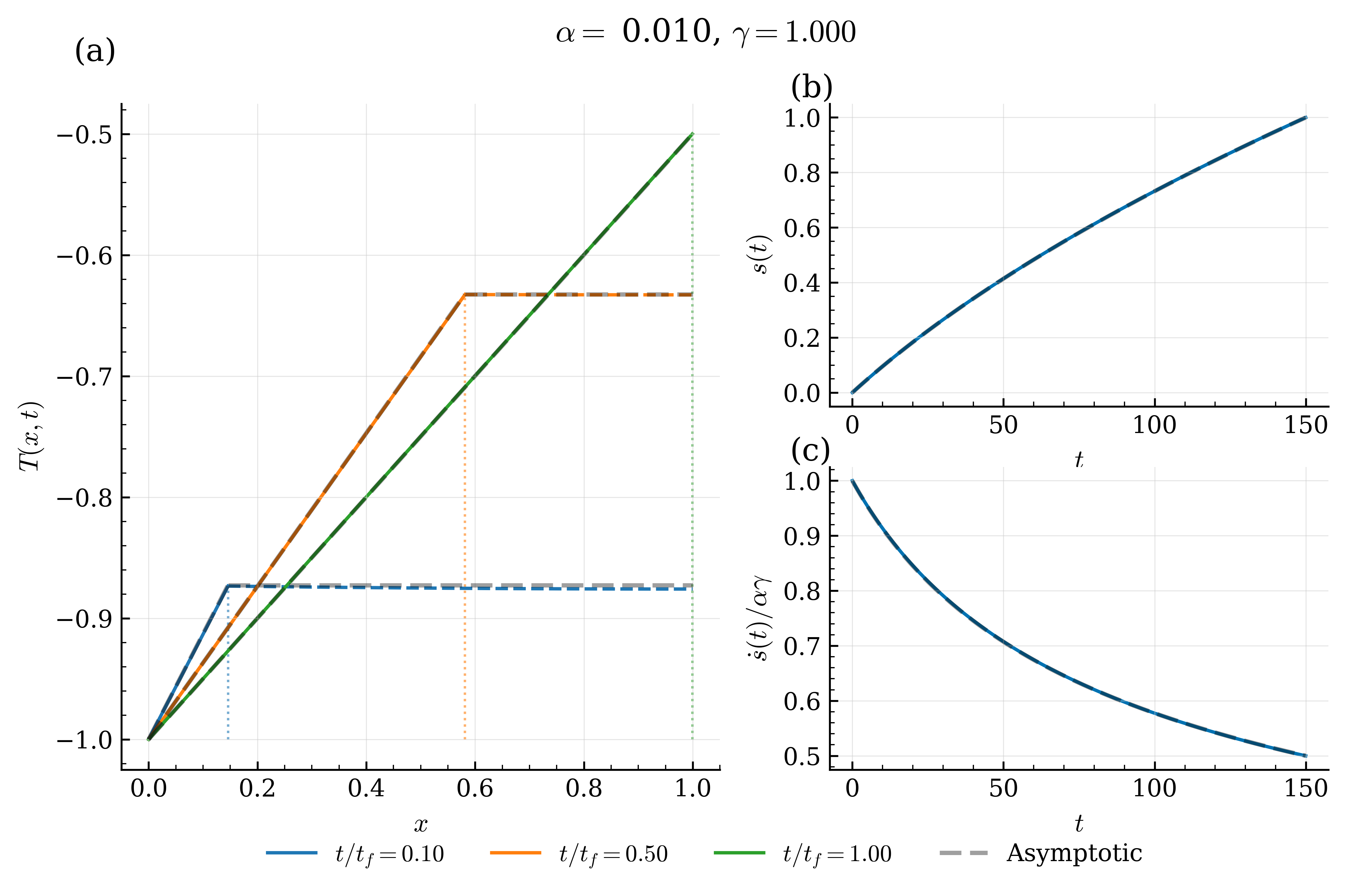} 
    \caption{Comparison of numerical (solid) and asymptotic (dashed) solutions for Case I for $\alpha = 0.01, \gamma = 1,k=c=1$. 
    (a) The temperature profiles at $t/t_f = 0.1,0.5$ and $1$; vertical dotted lines mark the interface position $s(t)$. (b) Interface position $s(t)$. (c) Interface speed 
    normalised by $\alpha \gamma$. The asymptotic temperature is given by \eqref{eqn:low alpha temperatures} and interface position and speed are given by \eqref{eqn:interface small alpha}.}
    \label{fig:alpha_low_gamma_moderate_regime_mosaic}
\end{figure}

We first consider that $\alpha \ll 1$ and $\gamma \sim \mathcal{O}(1)$. This is the case when the supercooling is weak. We introduce a rescaling of spatial and temporal variables, in order to balance the Stefan and kinetic conditions,
of the form 
\begin{equation}
    x = \chi/\gamma ; \qquad t = \tau /\alpha \gamma^2 ,
\end{equation}
with $\chi, \tau \sim \mathcal{O}(1)$ and because $\alpha \ll 1$, this is a long timescale. Similarly, we transform the interface position as $s = \sigma/\gamma$. Since we keep $\gamma \sim \mathcal{O}(1)$, this rescaling does not affect the spatial and interface positions, but it is convenient for the analysis. 
Therefore, the Stefan and kinetic conditions \eqref{eqn:interface conditions} become
\begin{equation}
    \sigma_\tau = k\left.\pdv{T^\mathrm{s}}{\chi}\right|_{\chi = \sigma} - \left.\pdv{T^\mathrm{l}}{\chi}\right|_{\chi = \sigma},
\end{equation}
and 
\begin{equation}
    \sigma_\tau = -T_{\mathrm{I}},
\end{equation}
respectively. The heat equations \eqref{eqn:non-dimensionalised problem} transform as 
\begin{equation}
    \alpha \pdv{T^\mathrm{s}}{\tau} = k \pdv[2]{T^\mathrm{s}}{\chi}, \qquad \alpha \pdv{T^\mathrm{l}}{\tau} =  \pdv[2]{T^\mathrm{l}}{\chi}.
    \label{eqn:rescaled heat equation}
\end{equation}
The form of \eqref{eqn:rescaled heat equation} suggests an asymptotic expansion 
in the small parameter $\alpha$ such that 
\begin{equation}
    \begin{aligned}
        T^{j} &= T^{j}_0 + \alpha T^{j}_{1} + \mathcal{O}(\alpha^2)\\
        \sigma &= \sigma_0 + \alpha \sigma_1 + \mathcal{O}(\alpha^2),
    \end{aligned}
\end{equation}
where $j \in \{\mathrm{s},\mathrm{l}\}$. Correspondingly, the interface temperature and speed, may be expanded and are equivalent up to a sign,
\begin{equation}
    T_{\mathrm{I}} = T_{I,0} + \alpha T_{I,1} = -\sigma_{0,\tau} - \alpha \sigma_{1,\tau}.
\end{equation}
To leading order in $\alpha \ll 1$
\begin{equation}
    \pdv[2]{T_0^j}{\chi} = 0,
\end{equation}
allowing solutions of the form 
\begin{equation}
    T_0^{j} = A^j(\tau) \chi + B^j(\tau),
\end{equation}
where $A^j$ and $B^j$ are integration constants, but may have an explicit time dependence. 
The boundary condition $T^\mathrm{s}(0,\tau) = -1$ sets $B^\mathrm{s} = -1$. On the other hand, using the interface boundary condition $T^\mathrm{s}(\chi =\sigma,\tau) = T_{\mathrm{I}}$ 
implies that $T_{I,0} =A^\mathrm{s} \sigma_0 -1 $, meaning that the leading order temperature profile in the solid is 
\begin{equation}
    T^{s}_0 = -1 + \left(\frac{1- \sigma_{0,\tau}}{\sigma_0} \right) \chi,
    \label{eqn:leading order solid temp}
\end{equation}
where we have used the kinetic condition at leading order, to replace the explicit dependence on the interface temperature with the interface speed.
The insulated boundary condition for the liquid temperature at $\chi = \gamma$, forces $A^{l} = 0$, since $\pdv{T^{\mathrm{l}}}{\chi} = 0$.
Using the same interface condition, $B^\mathrm{l} = T_{I,0}$. Hence, the temperature in the liquid to leading order in $\alpha \ll 1$ is
\begin{equation}
    T_0^{\mathrm{l}} = -\sigma_{0,\tau}.
    \label{eqn:leading order liquid temp}
\end{equation}
At leading order, the temperature in the solid is linear in space, while the liquid is uniform, but always at the interface temperature. To leading order, the Stefan condition keeps
its original form, since it has no explicit $\alpha$ dependence in this coordinate rescaling, such that 
\begin{equation}
    \sigma_{0,\tau} = k\left.\pdv{T^\mathrm{s}_0}{\chi}\right|_{\chi = \sigma_0} - \left.\pdv{T^\mathrm{l}_0}{\chi}\right|_{\chi = \sigma_0},
\end{equation}
and substituting equations \eqref{eqn:leading order solid temp} and \eqref{eqn:leading order liquid temp}, we obtain the differential equation 
\begin{equation}
    \sigma_{0,\tau} = k\frac{1-\sigma_{0,\tau}}{\sigma_0},
\end{equation}
for the rescaled, leading order interface position. With the initial condition that the interface is at the left-hand boundary, $\sigma_0(0) = 0$, we obtain
\begin{equation}
    \sigma_0 = k\left[ -1 + \left( 1+ \frac{2\tau}{k}\right)^{\frac{1}{2}}\right].
\end{equation}
Transforming back into the original system coordinates, we may write down the final expressions for the interface position and speed as
\begin{equation}
    s = \frac{k}{\gamma}\left[ -1 + \left( 1+ \frac{2\alpha \gamma ^2 t}{k}\right)^{\frac{1}{2}}\right] \quad \text{and} \quad
    \dot{s} =  \frac{\alpha \gamma}{\left( 1 + \frac{2 \alpha \gamma^2 t}{k}\right)^\frac{1}{2}},
    \label{eqn:interface small alpha}
\end{equation}
respectively which have been quoted in the literature before \cite{kyselicaRecalescenceDynamicsSolidification2020}. Moreover, the solid and liquid temperatures can be written as 
\begin{equation}
    T^\mathrm{s} = -1 + \frac{\gamma x}{k\left( 1+ \frac{2\alpha \gamma ^2 t}{k}\right)^{\frac{1}{2}}} \quad \text{and}\quad T^\mathrm{l}= -\frac{1}{\left( 1+ \frac{2\alpha \gamma ^2 t}{k}\right)^{\frac{1}{2}}}.
    \label{eqn:low alpha temperatures}
\end{equation}
Figure \ref{fig:alpha_low_gamma_moderate_regime_mosaic} shows a near perfect agreement between the asymptotic formulae and the numerical results. The square root
dependence on time is clear in Figures \ref{fig:alpha_low_gamma_moderate_regime_mosaic}\textcolor{blue}{b} and \ref{fig:alpha_low_gamma_moderate_regime_mosaic}\textcolor{blue}{c}.
Figure \ref{fig:alpha_low_gamma_moderate_regime_mosaic}\textcolor{blue}{a} further confirms that the conduction through the liquid is very weak, and it is almost always 
at the interface temperature. The interface temperature does not reach the melting temperature, despite the system being fully frozen with weak supercooling ($\alpha \ll 1$).
Since the kinetic transport rate is on the order of the conduction limited freezing rate, neither effect dominates, and hence why the final interface temperature is midway 
between the melting and initial supercooled temperatures. As the interface approaches the right-hand side boundary, it slows down, but reaches it in finite time and at a finite speed.
Using equation \eqref{eqn:freezing time definition}, the freezing time when $\alpha \ll 1$ is given by 
\begin{equation}
    t_f = \frac{1}{\alpha} \left(\frac{1}{2k} + \frac{1}{\gamma}\right),
    \label{eqn:freezing time small alpha}
\end{equation}
which may be thought of as a sum of two timescales, which will become more apparent in cases Ia and Ib.

The power of the system in this regime, may be written as 

\begin{equation}
    P = \frac{\dot{s}}{\alpha} =\frac{\gamma }{\left( 1+ \frac{2\alpha \gamma ^2 t}{k}\right)^{\frac{1}{2}}}
    \label{eqn:small alpha power}
\end{equation}
Therefore, $P \sim \mathcal{O}(\gamma)$ and so the magnitude of the initial power spike is controlled by the ratios of kinetic freezing rate to the conduction limited freezing rate,
which is consistent with our interpretation of the $\gamma$ parameter. It controls the rate at which energy is transported from the system. Note that we do not plot 
these functions in particular, since it is a rescaling of the interface speed.
Furthermore, the average power during the freezing process \eqref{eqn:Average Power definition} is given by 
\begin{equation}
        \bar{P} = \frac{1}{\frac{1}{\alpha} \left(\frac{1}{2k} + \frac{1}{\gamma}\right)} \int^{t_f}_0  \frac{\dot{s} }{\alpha} \mathrm{d}t 
                = \frac{2k \gamma}{2k + \gamma},
    \label{eqn:small alpha average power intergrated}            
\end{equation}
which is independent of $\alpha$, and is governed by the kinetic rate parameter and thermal conductivity ratio. However, we may also arrive at 
a form of the average power from equation \eqref{eqn: final - initial energy}. Starting of with the energy difference of the system between the initial 
and final state of the solidification process,
\begin{equation}
    \Delta E = -1+\frac{1}{\alpha}  -\int^1_0 \left[-1 + \frac{\gamma}{k + \gamma s(t_f)}x \mathrm{d}x \right] ,
\end{equation}
where we have written $T^{\mathrm{s}}$ purely in terms of the interface position, because $s(t_f) = 1$.
Therefore, the change in energy of the system when $\alpha \ll 1$ is
\begin{equation}
    \Delta E = \frac{1}{\alpha} - \frac{\gamma}{2\left(k + \gamma\right)} .
\end{equation}
The left-hand term is bounded between 0 and 1, meaning that all the latent heat from the material is released during the freezing process, par a small correction,
which represents the energy taken up by the kinetic effects required for the interface to reach the equilibrium melting temperature.

After some algebraic manipulation, we may arrive at the average power using the alternative definition
\begin{equation}
    \bar{P} = \frac{\Delta E}{t_f}
            = \frac{2k \gamma}{2k + \gamma} - \alpha\frac{\gamma^2 k}{(\gamma + k)(\gamma + 2k)}.
    \label{eqn:small alpha average power difference}            
\end{equation}
Equations \eqref{eqn:small alpha average power intergrated} and \eqref{eqn:small alpha average power difference} are clearly equal to leading order in $\alpha$, but \eqref{eqn:small alpha average power difference}
includes an additional term in $\mathcal{O}(\alpha)$. This discrepancy is easily explained since the left-hand term in \eqref{eqn:Dimensionless energy equation}, assumes that the heat equation is fully satisfied \cite{myersEnergyConservationOnephase2012}, while to leading order in our analysis,
it is not. Hence, the two equations differ by a corrective term on the order of $\mathcal{O}(\alpha)$. Therefore, we are able to study the dynamic power output to leading order, while we know
the average power, up to a first order correction.

The efficiency is 
\begin{equation}
    \eta = 1- \dfrac{\alpha \gamma}{2(\gamma + k)},
    \label{eqn:efficiency small alpha}
\end{equation}
meaning that this regime is very efficient. Almost all the energy of the system is released once fully frozen, up to a small correction in $\alpha$. Because of the small amount of supercooling, only a small amount of sensible heat is retained in the system.

\subsubsection{Case Ia: Weak Kinetic Transport Rate \texorpdfstring{$\gamma \ll 1$}{gamma << 1}}
\begin{figure}[htbp]
  \centering
    \includegraphics[width=\textwidth]{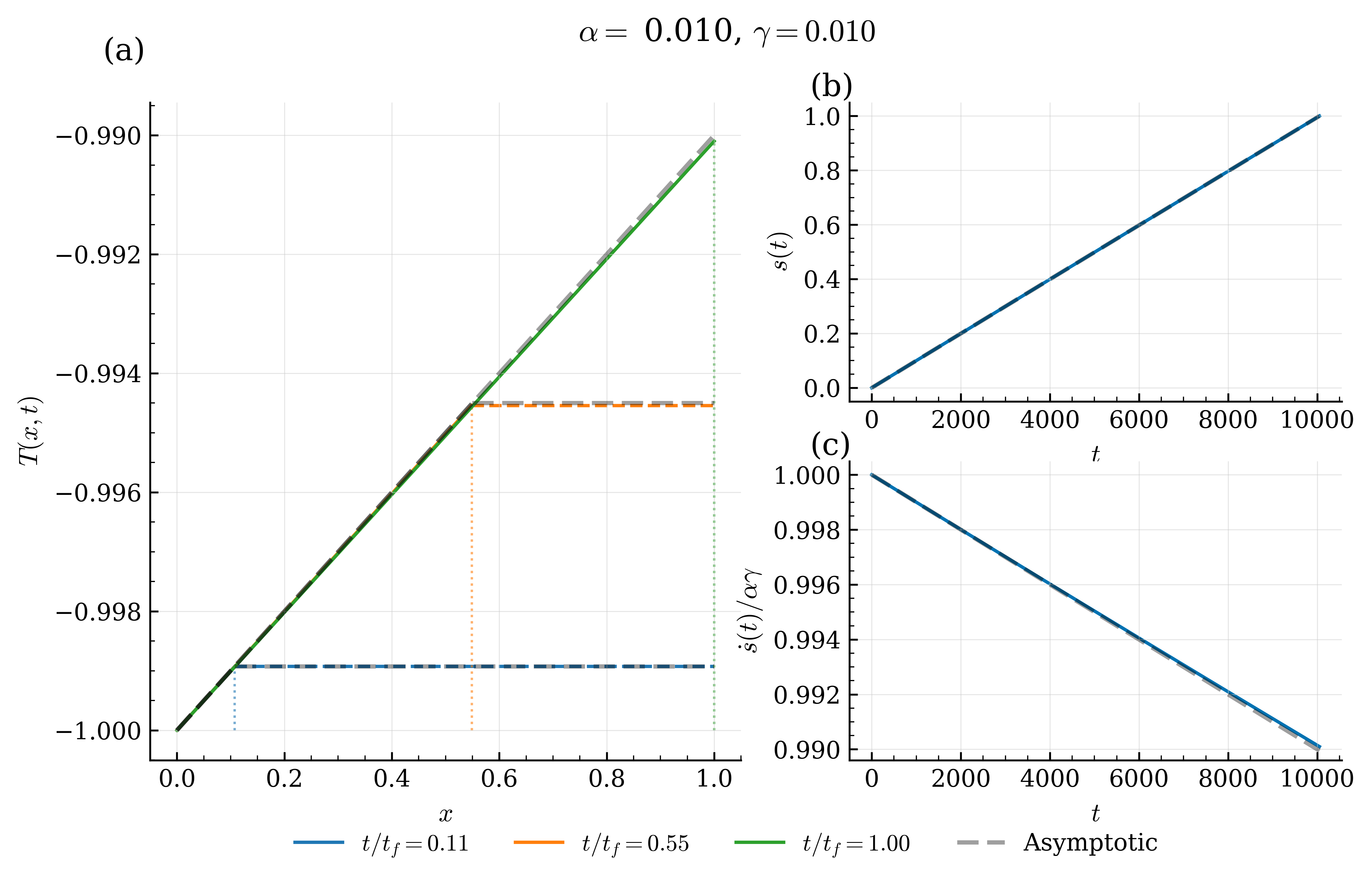} 
    \caption{Comparison of numerical (solid) and asymptotic (dashed) solutions for Case Ia for $\alpha = 0.01, \gamma = 0.01,k=c=1$. 
    (a) The temperature profiles at $t/t_f = 0.1,0.5$ and $1$; vertical dotted lines mark the interface position $s(t)$. (b) Interface position $s(t)$. (c) Interface speed 
    normalised by $\alpha \gamma$. The asymptotic temperature is given by \eqref{eqn:low alpha, low gamma temperatures} and the interface position and speed are given by \eqref{eqn:interface small alpha small gamma}}
    \label{fig:alpha_low_gamma_low_regime_mosaic}
\end{figure}

Equation \eqref{eqn:interface small alpha} is valid for $\alpha \ll 1$ and while we assumed $\gamma \sim \mathcal{O}(1)$, the $\gamma$ parameter only appears through the time 
and spatial rescalings, meaning that it is valid for all values of $\gamma$. Nonetheless, it permits distinct sub-limits to be taken. Case Ia is distinguished when the system is kinetic freezing rate limited.
This can be motivated through equation \eqref{eqn:freezing time small alpha}, where if $\gamma \ll 1$ then the freezing time is dominated by the kinetic term and
hence $t_f \sim \mathcal{O}(1/\alpha \gamma)$. Therefore, we introduce another time rescaling such that 
\begin{equation}
    \tilde{\tau} = \alpha \gamma t,
\end{equation}
where $\tilde{\tau} \sim \mathcal{O}(1)$.
Then the interface position becomes 
\begin{equation}
    s = \frac{k}{\gamma} \left[ -1 + \left( 1+ \frac{2 \gamma \tilde{\tau}}{k}\right)^{\frac{1}{2}}\right].
\end{equation}
Taking the Taylor expansion when $\gamma$ is small up to $\mathcal{O}(\gamma^3)$, returning to the original time scaling and doing the same for the interface speed we get 
\begin{equation}
    s = \alpha \gamma t - \frac{\alpha^2 \gamma^3}{2k}t^2 + \mathcal{O}(\gamma^5) \quad \text{and} \quad \dot{s} = \alpha \gamma - \frac{\alpha^2 \gamma^3}{k}t + \mathcal{O}(\gamma^5),
    \label{eqn:interface small alpha small gamma}
\end{equation}
and therefore the leading order behaviour is linear in time. In Figure \ref{fig:alpha_low_gamma_low_regime_mosaic}, we see excellent agreement between the asymptotics.
In this regime, it is the kinetics which limit the transport, meaning that even though the material has fully frozen,
it remained very close to being fully undercooled as shown in Figure \ref{fig:alpha_low_gamma_low_regime_mosaic}\textcolor{blue}{a}. 
By the same arguments, the temperature profiles up to first order terms in $\gamma$ may be written as 
\begin{equation}
    T^{\mathrm{s}} = -1 + \frac{\gamma}{k} x \quad \text{and} \quad T^{\mathrm{l}} =-1 + \frac{\alpha \gamma^2}{k}t.
    \label{eqn:low alpha, low gamma temperatures}
\end{equation} 
Both temperature profiles are quasi-steady as per the leading order equation, where the solid's time dependence appears only through the motion of the interface, and the liquid is spatially uniform but steady at all times. From \Cref{fig:alpha_low_gamma_low_regime_mosaic}\textcolor{blue}{c}, we see that the interface position is not constant, which is why \eqref{eqn:interface small alpha small gamma}
is expanded up to $\mathcal{O}(\gamma^3)$. 


From equation \eqref{eqn:interface small alpha small gamma} it becomes clear that the freezing time is 
\begin{equation}
    t_f = \frac{1}{\alpha \gamma},
\end{equation}
which is exactly one of the terms from equation \eqref{eqn:freezing time small alpha}. This process is limited by the kinetic freezing rate, and since $\alpha \gamma \ll 1$, $t_f \gg 1$, which can also be seen from Figure \ref{fig:alpha_low_gamma_low_regime_mosaic},
meaning that this process is relatively slow.

The power takes the same form as \eqref{eqn:small alpha power}, but with the appropriate equation for the interface speed. 
However, we can take the sub-limit directly for the average power. Up to order $\mathcal{O}(\gamma)$ when $\gamma \ll 1$, the Taylor expansion of \eqref{eqn:small alpha average power difference}
is 
\begin{equation}
    \bar{P} = \gamma + \mathcal{O}(\gamma^2).
\end{equation}
Therefore, when both the supercooling and kinetic freezing rates are small, the average power is directly limited by the kinetics. The interface remains very close to 
the supercooling temperature, with a vanishingly small amount of latent heat contribution, which only appears at the $\mathcal{O}(\gamma^2)$ term.

Similarly, using \eqref{eqn:efficiency small alpha}, the efficiency in this limit is 
\begin{equation}
    \eta = 1-\dfrac{\alpha \gamma}{2k}.
\end{equation} 
In this case $\alpha, \gamma \ll 1$ so that the corrective term is very small, meaning this regime is very efficient. Because this is kinetic effects limited, the system stays
close to the supercooled temperature; at the end of the freezing process, there is negligible amount of specific heat left, which is consistent with the interpretation of the $\gamma \sim \mathcal{O}(1)$ case.
\subsubsection{Case Ib: Strong Kinetic Transport Rate \texorpdfstring{$\gamma \gg 1$}{gamma >> 1}}
In this case, we are considering $\gamma \gg 1$. Then from the freezing time \eqref{eqn:freezing time small alpha}, the appropriate time rescaling becomes
\begin{equation}
    \tilde{\tau} = 2\alpha k t.
\end{equation}
Substituting this into equation \eqref{eqn:interface small alpha}, and rearranging 
\begin{equation}
    s = -\frac{1}{\gamma} + \sqrt{\tilde{\tau}} \left(1 + \frac{k^2}{\gamma^2 \tilde{\tau}}\right)^{\frac{1}{2}}.
\end{equation}
Therefore, the leading order interface position and speed are given by 
\begin{equation}
    s= \left(2\alpha k t\right)^\frac{1}{2} \quad \text{and} \quad \dot{s} = \left(\frac{\alpha k }{2t}\right)^\frac{1}{2},
    \label{eqn:interface small alpha large gamma}
\end{equation}
in the original temporal scaling. Similarly, the temperature profiles in both phases are given by 
\begin{equation}
    T^{\mathrm{s}} = -1 + \frac{x}{\left( 2 \alpha k t\right)^{\frac{1}{2}}} \quad \text{and} \quad T^{\mathrm{l}} = -\frac{1}{\gamma} \left(\frac{k}{2\alpha t} \right)^{\frac{1}{2}}.
    \label{eqn:low alpha, high gamma temperatures}
\end{equation}

In this limit, the system is limited by the conduction freezing rate, where the kinetic freezing rate is effectively infinite.
\begin{figure}[htbp]
    \includegraphics[width =\textwidth]{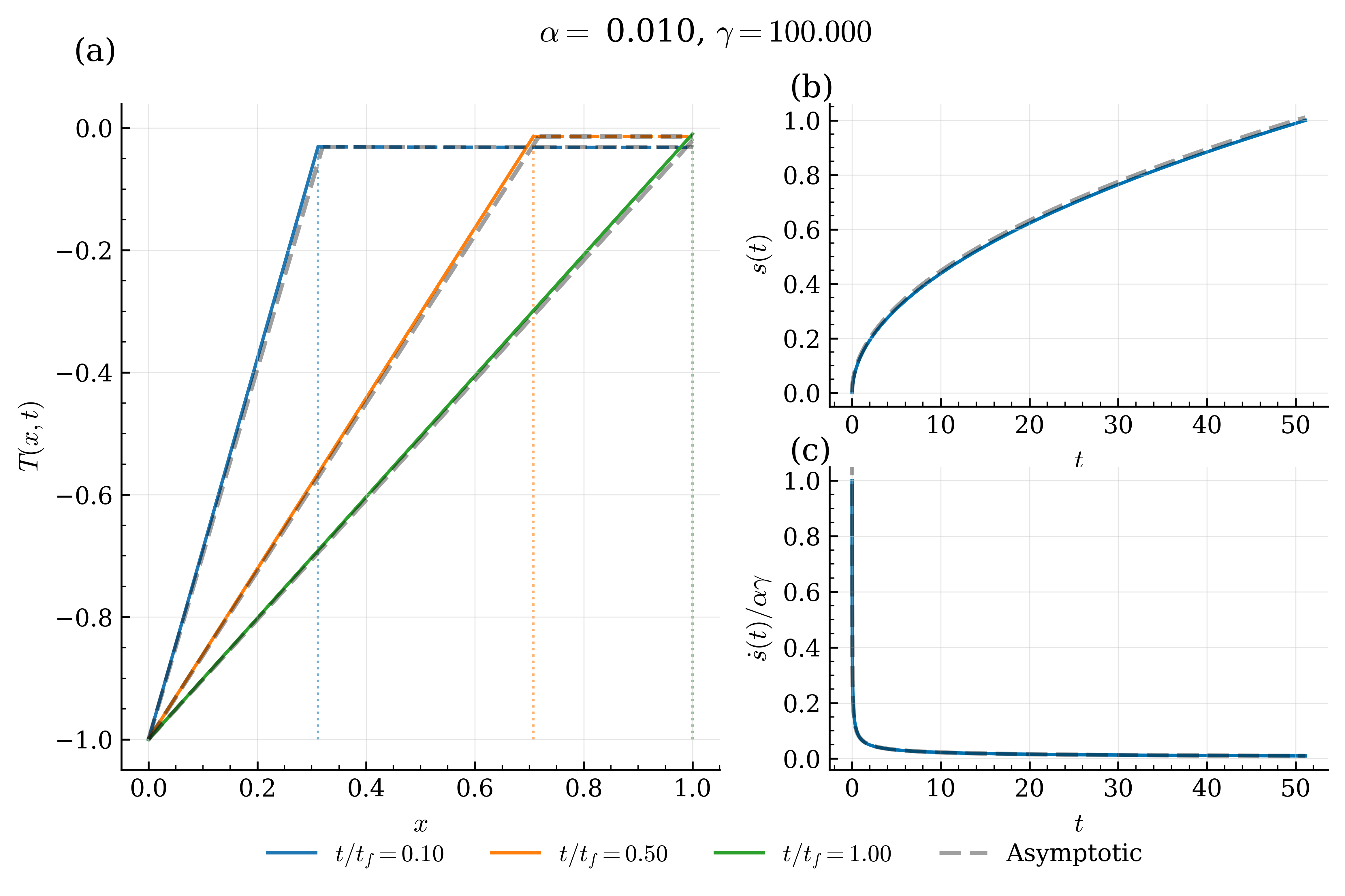}
    \caption{Comparison of numerical (solid) and asymptotic (dashed) solutions for Case Ib for $\alpha = 0.01, \gamma = 100.0,k=c=1$. 
    (a) The temperature profiles at $t/t_f = 0.1,0.5$ and $1$; vertical dotted lines mark the interface position $s(t)$. (b) Interface position $s(t)$. (c) Interface speed 
    normalised by $\alpha \gamma$. The asymptotic temperature is given by \eqref{eqn:low alpha, high gamma temperatures} and the interface position and speed are given by \eqref{eqn:interface small alpha large gamma}.}
    \label{fig:alpha_low_gamma_high_regime_mosaic}
\end{figure}
To leading order, equation \eqref{eqn:interface small alpha large gamma} is identical to the classical undercooled Stefan problem \cite{davisTheorySolidification2001a,PhaseChangeProblems2012,fontOnedimensionalSolidificationSupercooled2013},
in which the interface temperature is always assumed to be at the melting temperature, $T_{\mathrm{m}}$, and because of the square root dependence on time, the model predicts that the interface speed is infinite initially. 
The leading order solution in Figure \ref{fig:alpha_low_gamma_high_regime_mosaic}\textcolor{blue}{c} diverges at $t=0$, though Figures \ref{fig:alpha_low_gamma_high_regime_mosaic}\textcolor{blue}{b} and \ref{fig:alpha_low_gamma_high_regime_mosaic}\textcolor{blue}{c},
show good agreement with the asymptotic results of equation \eqref{eqn:interface small alpha large gamma}. This is an artifact of the late time expansion, and could be regularised through considering an early time expansion alongside.
Since the full system is initially supercooled, then even if it is limited by the conduction, it must still equilibrate to the melting temperature. From Figure \ref{fig:alpha_low_gamma_high_regime_mosaic}\textcolor{blue}{a},
the interface is almost at the melting temperature, despite only being $10 \%$ frozen. Once, it has reached the melting temperature, the system behaves like the classical Stefan problem. This motivates the idea of two time scales 
in this regime. Over the first timescale the system experiences rapid recalescence, from the supercooled temperature to the equilibrium melting temperature, where the system is dominated by kinetic effects; the second timescale is the thermal timescale which is substantially larger.
Consequently, the freezing time in this limit can be written as 
\begin{equation}
    t_f  = \frac{1}{2\alpha k},
\end{equation}
which is also one of the terms in equation \eqref{eqn:freezing time small alpha}.

Analogously to case Ia, the dynamic power has the same functional form as the corresponding interface speed,
but we may take $\gamma \gg 1$ sub-limitt for the average power, meaning that 
\begin{equation}
    \bar{P} = 2k - \alpha k,
\end{equation}
which is accurate to leading order in $\mathcal{O}(1/\gamma)$.

The large gamma limit of \eqref{eqn:efficiency small alpha} reveals that 
\begin{equation}
    \eta = 1-\frac{\alpha}{2},
\end{equation}
which is independent of $\gamma$, and is limited by the release of latent heat in the system.

\subsection{Large Supercooling \texorpdfstring{$\alpha \gg 1$}{alpha >> 1}} \label{sec: large alpha}
The analysis for the case when $\alpha \gg 1$ is less obvious, and the solutions depend on the relative size of the kinetic transport rate parameter $\gamma$.
However, we will show that there exists an overlap between cases Ia and III, and similarities in general between cases Ia, II and III. The analysis is initially the same
for cases II and III, where we assume that $\alpha \gg 1$. We choose to rescale the time as 
\begin{equation}
    \tau = \alpha \gamma t,
\end{equation}
which balances the kinetic equation such that $s_\tau = -T_{\mathrm{I}}$. The heat equations in \eqref{eqn:non-dimensionalised problem} transform to 
\begin{equation}
    \pdv{T^{\mathrm{s}}}{\tau} = \frac{k}{\alpha \gamma} \pdv[2]{T^{\mathrm{s}}}{x} \quad \text{and} \quad  \pdv{T^{\mathrm{l}}}{\tau} = \frac{1}{\alpha \gamma} \pdv[2]{T^{\mathrm{l}}}{x},
    \label{eqn:large supercooling heat}
\end{equation}
and the Stefan condition in \eqref{eqn:interface conditions} becomes 
\begin{equation}
    \gamma s_\tau = k\left.\pdv{T^{\mathrm{s}}}{x}\right|_{x=s} - \left.\pdv{T^{\mathrm{l}}}{x}\right|_{x=s}.
    \label{eqn:large supercooling stefan}
\end{equation}
Now, the analysis will further depend on the relative sub-limit of $\alpha \gamma$.
\subsubsection{Case II: Relative Strong Kinetic Transport Rate \texorpdfstring{$\gamma \gg 1/ \alpha$}{gamma >> 1/alpha}} \label{sec: large alpha, large gamma relative}
First, we choose the limit where $\alpha \gamma \gg 1$. Since, $\alpha \gg 1$, $\gamma$ can be absolutely small as well as absolutely large, depending on the exact value of $\alpha$. 
To leading order \eqref{eqn:non-dimensionalised problem} becomes
\begin{equation}
      \pdv{T^{j}}{\tau} = 0,
\end{equation} 
meaning the solutions are constant in time. From the initial conditions \eqref{eqn: ICs}, $T^{\mathrm{l}} = -1$, and from temperature continuity at 
the interface we must have that
\begin{equation}
    T^{j} = T_{\mathrm{I}} = -1.
\end{equation}
From the kinetic condition, we automatically have the trivial leading order solution 
\begin{equation}
    s = \tau \quad \text{and} \quad s_\tau = 1.
\end{equation}
However, it is clear that this does not satisfy the Stefan condition, which motivates the need for a parameter expansion. Therefore, we 
look for an expansion in a small parameter $\varepsilon$, such that 
\begin{equation}
    T^{j}(x,\tau)= -1 + \varepsilon T_{1}^{j}(x,\tau)  + \mathcal{O}(\varepsilon^2). 
    \label{eqn:large alpha large gamma relative temperature expansion}
\end{equation}
We may also expand the interface temperature and position in the same manner, using the kinetic condition such that 
\begin{equation}
    T_{\mathrm{I}}(\tau) = -1 + \varepsilon T_{\mathrm{I},1}(\tau)+ \mathcal{O}(\varepsilon^2); \qquad s(\tau) = \tau + \varepsilon s_1(\tau)  + \mathcal{O}(\varepsilon^2).
\end{equation}
A natural approach would be to balance terms from the above equation in the Stefan condition in \eqref{eqn:large supercooling stefan} which would suggest $\varepsilon = \gamma$.
However, our assumptions $\alpha \gg 1$ and $\gamma \gg 1/\alpha$ do not require $\gamma$ to be small, since $\gamma$ may be $\mathcal{O}(1)$ or larger, meaning that $\gamma$ cannot be the small parameter
in this regime. We instead look for a boundary layer solution near the moving interface
\begin{equation}
    x = s(\tau) \pm \delta X, 
\end{equation}
where $\delta \ll 1$, $X$ is the stretched coordinate around the interface and the upper and lower signs correspond to the liquid and solid respectively; the transformation for both phases follows as
\begin{equation}
    \pdv{ T^{j}_{1}}{\tau} \mp \frac{s_\tau}{\delta} \pdv{ T^{j}_{1}}{X} = \frac{1}{\alpha \gamma} \frac{1}{\delta^2} \pdv[2]{ T^{j}_{1}}{X},
\end{equation}
up to the parameter $k$ with the appropriate balance being 
\begin{equation}
    \delta = \frac{1}{\alpha \gamma},
\end{equation}
since $s_\tau \sim \mathcal{O}(1)$, to leading order. Through this balance, we obtain the following solutions 
\begin{equation}
    T^{j}_1 = A^{j} e^{\mp X s_\tau} + B^{j},
\end{equation}
where $A^{j},B^{j}$ are constants of integration. However, the lower sign which is for the solid phase,
cannot physically exist, given $X >0$ always, meaning that the solution blows up. Hence, a boundary layer near the interface cannot exist for the solid, and
we take only the liquid solution. Now, the Stefan condition may be appropriately balanced since $\pdv{T^{\mathrm{l}}}{x} \sim \mathcal{O}\left(\frac{\varepsilon}{\delta}\right)$
which leads to 
\begin{equation}
    \varepsilon = \frac{1}{\alpha},
\end{equation}
which is consistent with the assumption of $\alpha \gg 1$. As $X \rightarrow \infty$, $T^{\mathrm{l}}_1 \rightarrow 0$, forcing
$B^{\mathrm{l}} = 0$. From the interface boundary condition, we have that $A^{\mathrm{l}} = T_{I,1}$ and therefore the temperature in the liquid is
\begin{equation}
    T^{\mathrm{l}} = -1 + \frac{T_{I,1}}{\alpha}e^{-X s_\tau}.
\end{equation}
Therefore, the $\mathcal{O}(1)$ balance in $\alpha$ from the Stefan condition is
\begin{equation}
    T_{I,1} = 1.
\end{equation}
However, from the kinetic condition, it follows that $s_{1} = -\tau$. Combining the corrective terms, the next order solutions for the interface position and
speed in the original coordinate system are 
\begin{equation}
    s = \gamma(\alpha -1)t \quad \text{and} \quad  \dot{s} = \gamma(\alpha -1).
    \label{eqn:interface large alpha, large gamma relative}
\end{equation} 
Note that to leading order this has the same form as \eqref{eqn:interface small alpha small gamma}, but differ very much in their respective corrective terms.

We turn our attention back to the solid phase. From the parameter balance in the Stefan condition we know that the solid does not contribute to the solution, but we 
require temperature continuity at the interface, which must be $-1 + \frac{1}{\alpha}$, which is independent of time. We may now treat the temperature in the solid
as an independent subdominant problem,
\begin{equation}
    \begin{split}
        &\pdv{T^{\mathrm{s}}_1}{\tau} = \frac{k}{\alpha \gamma} \pdv[2]{T^{\mathrm{s}}_1}{x}, \qquad  0<x<s,\\
        & T_{1}^{\mathrm{s}}(0,\tau)= 0, \\
        & T_{1}^{\mathrm{s}}(s,\tau) = 1,
    \end{split}
\end{equation}
where $s$ is given by \eqref{eqn:interface large alpha, large gamma relative}. $T_1^{\mathrm{s}}$ varies smoothly from 0 to 1, between the left boundary and the interface, implying 
that a boundary layer must exist at $x = 0$. Introducing another stretched coordinate $Y$ such that $x = \xi Y$, with $\xi$ being the width of
the boundary layer, the balance in the heat equation means that 
\begin{equation}
    \xi = \sqrt{\frac{k}{\alpha \gamma}}.
\end{equation}
The problem therefore becomes 
\begin{equation}
    \pdv{T^{\mathrm{s}}_1}{\tau} =  \pdv[2]{T^{\mathrm{s}}_1}{Y}, \qquad 0 < Y < s/\xi.
\end{equation}
To leading order the upper range of the domain of the solid is 
\begin{equation}
    Y < \sqrt{\alpha \gamma \tau^2}.
\end{equation}
Given our assumptions that $Y,\tau, k \sim \mathcal{O}(1)$ and that $\alpha \gamma \gg1 $, the solid effectively experiences a semi-infinte domain. The width of 
the boundary layer, is much smaller than the position of the interface, and this system permits a similarity solution, such that 
\begin{equation}
    T_1^{\mathrm{s}} = \erf\left(\frac{Y}{\sqrt{4\tau}}\right).
\end{equation}
Therefore, the solution accurate up to order $\mathcal{O}(1/\alpha)$ is
\begin{equation}
    T^{\mathrm{s}} = -1 + \frac{1}{\alpha} \erf \left( \frac{x}{\sqrt{4 k t }}\right) \quad \text{and} \quad
     T^{\mathrm{l}} = -1 + \frac{1}{\alpha} e^{-\dot{s}\left(x-s\right) },
    \label{eqn:alpha large, gamma relative large temperature}
\end{equation}
where the expressions for $s$ and $\dot{s}$ are given by \eqref{eqn:interface large alpha, large gamma relative}.
While the travelling-wave and error function behaviour has been quoted previously in the literature in Stefan problems \cite{myersOnephaseReductionStefan2015,charachPlanarSolidificationUndercooled1993,kyselicaRecalescenceDynamicsSolidification2020,evansAsymptoticResultsStefan2000},
we have shown that it holds in a finite domain, and specified the conditions on the kinetic rate parameter, under which this solution holds. 

The boundary layer solution, holds as long as the interface is far away enough from the boundary at $x=1$, meaning this solution begins to break down if 
\begin{equation}
    1-s = \mathcal{O}\left(\frac{1}{\alpha \gamma}\right).
\end{equation}
This means that the exponent in \eqref{eqn:alpha large, gamma relative large temperature} is $\mathcal{O}(1)$ and the solution no longer asymptotically satisfies the zero-flux boundary condition. However, using a method of images idea, we can 
add another travelling wave, which is reflected around the point $x=1$, such that the zero-flux condition is satisfied exactly. The reflected
term may be written as, 
\begin{equation}
    T_{\mathrm{r}} = \frac{1}{\alpha} e^{-\dot{s}(2-x-s)},
    \label{eqn:reflected term}
\end{equation}
such that $x \rightarrow 2-x$, and accordingly, $T^{j} \rightarrow T^{j} + T_{\mathrm{r}}$, where the reflected term is added to both phases, since we require 
temperature continuity at the interface. $\erf(z)\rightarrow 1$ as $z \rightarrow \infty $, meaning that at $x=s$, 
\begin{equation}
    T_{\mathrm{I}} = -1 + \frac{1}{\alpha}\left[ 1 + e^{-2\dot{s}(1-s)}\right].
\end{equation}
The composite solution satisfies the zero flux boundary condition because the flux is given by
\begin{equation}
    \pdv{T^{\mathrm{l}}}{x}  = \frac{1}{\alpha} \left[-\dot{s} e^{-\dot{s} \left(x-s\right)} +\dot{s} e^{-\dot{s}(2-x-s)} \right],
\end{equation}
and both terms cancel at $x = 1$. The boundary condition at $x=0$ is also satisfied, because the wave term is exponentially small. Note that previously we said that the boundary layer exists in the solid, near the 
interface. However, this is a \emph{different} boundary layer, of the same thickness, but near $2-s$, rather than $s$. 
This composite solution satisfies the Stefan condition, 
\begin{equation}
    \frac{\dot{s}}{\alpha} = k\frac{\dot{s}}{\alpha} e^{-2\dot{s}(1-s)}  + \frac{\dot{s}}{\alpha} - \frac{\dot{s}}{\alpha} e^{-2\dot{s}(1-s)},
\end{equation}
which is satisfied exactly if $k = 1$. Therefore, for the composite solution, we take $k=1$.
\begin{figure}[htbp]
  \centering
    \includegraphics[width=\textwidth]{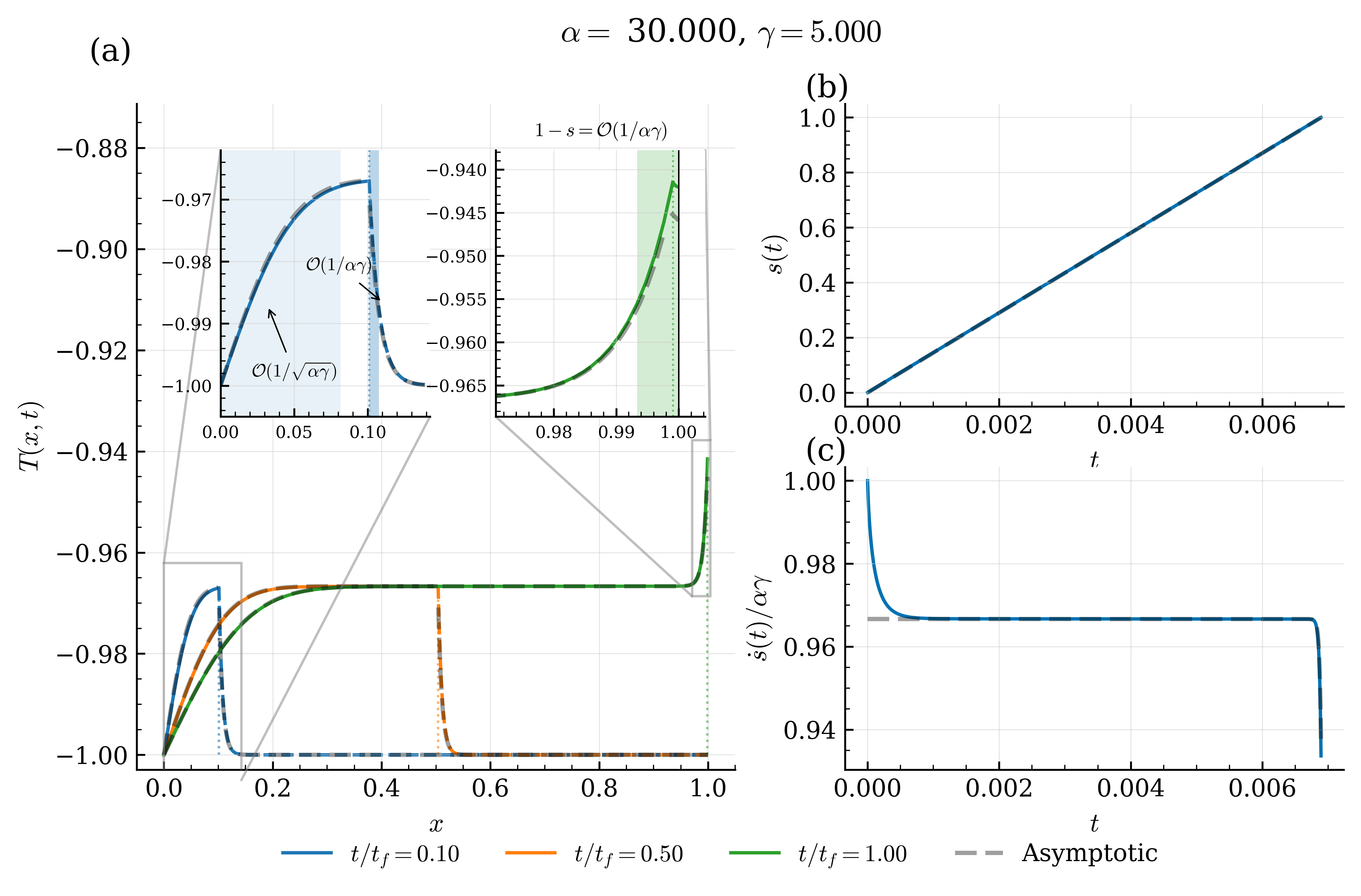} 
    \caption{Comparison of numerical (solid) and asymptotic (dashed) solutions for Case II for $\alpha = 30, \gamma = 5,k=c=1$. 
    (a) The temperature profiles at $t/t_f = 0.1,0.5$ and $1$; vertical dotted lines mark the interface position $s(t)$; boundary layers at $x=0$, $x=s$ and $x=1$ are highlighted. (b) Interface position $s(t)$. (c) Interface speed 
    normalised by $\alpha \gamma$. The asymptotic temperature is given by \eqref{eqn:alpha large, gamma relative large temperature} and \eqref{eqn:reflected term}. The interface position is given by \eqref{eqn:interface large alpha, large gamma relative} while the interface speed is given by \eqref{eqn:interfae speed exponential correction}.}
    \label{fig:alpha_high_gamma_high_regime_mosaic}
\end{figure}
However, from the temperature continuity above and the kinetic condition, we get a transcendental form for
the interface speed 
\begin{equation}
    \dot{s} = \gamma (\alpha -1) - \gamma e^{-2\dot{s} (1-s)}.
\end{equation}
The first term is the dominant balance, as we have already established, and the second term is boundary layer correction term
which only becomes important, near the right-hand side boundary. Therefore, we may substitute the dominant terms into the exponent,
to approximate the boundary layer correction and obtain the result directly as 
\begin{equation}
    \dot{s} \approx \gamma(\alpha - 1) - \gamma e^{-2 \gamma(\alpha - 1)(1- \gamma(\alpha - 1)t)}. 
    \label{eqn:interfae speed exponential correction}
\end{equation}
While this exponential correction is important for the interface speed, the coefficient in front of this term for the position
is $\mathcal{O}(1/\alpha^2\gamma)$, which is much smaller than the dominant behaviour with coefficients $\alpha \gamma $ and just $\gamma$. Therefore, even when the exponent becomes $\mathcal{O}(1)$, the interface position 
can be safely taken to be linear.

\Cref{fig:alpha_high_gamma_high_regime_mosaic} shows near perfect agreement in the temperatures and interface quantities.
In \Cref{fig:alpha_high_gamma_high_regime_mosaic}\textcolor{blue}{a} we show insets of all instances of the boundary layers, with their corresponding thicknesses, verifying
their existences. It is clear, that the finite size of the system, produces non-trivial behaviour when the interface position gets close to the other boundary. From \Cref{fig:alpha_high_gamma_high_regime_mosaic}\textcolor{blue}{b} and \Cref{fig:alpha_high_gamma_high_regime_mosaic}\textcolor{blue}{c}, it can also be seen 
that the dominant position is linear in time, and the exponential terms do not contribute at all, while they become non-negligible in late time 
regime in the speed. \Cref{fig:alpha_high_gamma_high_regime_mosaic}\textcolor{blue}{c} shows non-trivial behaviour at early times, for which we are unable to obtain solutions. 

The composite solution only contributes to the late dynamics of the system, meaning that it does not 
enter into the metrics which we compute, and therefore for the remainder of this section we use the solutions
given by \eqref{eqn:alpha large, gamma relative large temperature}, which are correct up to $\mathcal{O}(1/\alpha)$.
From \eqref{eqn:interface large alpha, large gamma relative}, the freezing time is given by 
\begin{equation}
    t_f = \frac{1}{\gamma(\alpha -1)}.
    \label{eqn:freezing time large alpha}
\end{equation}
We now turn our attention to the power as a function of time. From equation~\eqref{eqn:alpha large, gamma relative large temperature} we have 
\begin{equation}
    P = \frac{1}{\alpha} \left(\frac{k}{\pi  t }\right)^{\frac{1}{2}}.
\end{equation} 
The average power, is therefelicaRecalescenceDynamicsSolore 
\begin{equation}
    \bar{P} = \gamma(\alpha -1) \int_0^{t_f} \frac{1}{\alpha} \left(\frac{k}{\pi  t }\right)^{\frac{1}{2}} \mathrm{d}x 
            =\left(\frac{\alpha -1}{\alpha^2 }\right)^{\frac{1}{2}} \left(\frac{4k \gamma}{\pi}\right)^\frac{1}{2}.
    \label{eqn: average power large alpha, large gamma relative}
\end{equation}
Therefore in this case, the average power is proportional to the square root of kinetic transport rate parameter, and has a non-trivial dependence on $\alpha$. For 
very large supercooling, the average power is inversely proportional to the square root of $\alpha$. While this result was derived for $\alpha \gg 1$, 
the average power has a maximum with respect to $\alpha$, which is at 
\begin{eqnarray}
    \alpha^* = 2,
\end{eqnarray}
meaning that the power output of the system can be maximised at a specific amount of supercooling. However, this is nuanced since the average power definition assumes 
that the full heat equation is satisfied, which our asymptotic results do not, analogously to \Cref{sec:small alpha}, meaning that we can write an expression for the 
average power, which is accurate to a higher order. However, our former result is good enough, and we refer the reader to \Cref{app:large alpha relative large gamma power} for details of 
the higher order term.

The efficiency can be written in terms of the average power as 
\begin{equation}
        \eta = \alpha t_f \bar{P} 
        = \left(\dfrac{4k}{\pi \gamma (\alpha -1)} \right)^{\frac{1}{2}}.
\end{equation}
Previous expressions of the efficiency were expanded around 1, which is not true in this case and decreases as the inverse square root of $\alpha$ and $\gamma$. 
In this case, the bulk of the energy is not delivered by the freezing time, which is much shorter than the conduction timescale, which is why the efficiency is lower than previous cases.
\subsubsection{Case III: Relative Weak Kinetic Transport Rate \texorpdfstring{$\gamma \ll 1/ \alpha$}{gamma << 1/alpha}}
Returning to \eqref{eqn:large supercooling heat} and \eqref{eqn:large supercooling stefan}, we now assume that $\alpha \gamma \ll 1$ whilst retaining $\alpha \gg 1$.
The leading order solution must satisfy
\begin{equation}
    \pdv[2]{T^{j}}{x} = 0.
\end{equation}
Similarly to \eqref{eqn:leading order solid temp}, the leading order solution is determined by the initial and boundary conditions $T^{j} = -1$. However, the current case has strong supercooling and a relatively weak kinetic transport rate, meaning
that the temperature of the system must be close to the supercooling temperature. A small parameter expansion in $\gamma$, balances the Stefan condition in \eqref{eqn:large supercooling stefan} such that 
\begin{equation}
    T^{j}(x,\tau)= -1 + \gamma T_{1}^{j}(x,\tau)  + \mathcal{O}(\gamma^2). 
\end{equation}

Remembering that the expansion in $\gamma$ also applies to the interface position and temperature, we can write the full solutions in the two phases as 
\begin{equation}
    T^{\mathrm{s}} = -1 + \gamma \frac{T_{\mathrm{I},1}}{\tau}x; \qquad T^\mathrm{l} = -1 + \gamma T_{\mathrm{I},1}.
\end{equation}
Therefore, the $\mathcal{O}(\gamma)$ balance in the Stefan condition is 
\begin{equation}
    1 = k\frac{T_{\mathrm{I},1}}{\tau},
\end{equation}
meaning that the interface position correction is 
\begin{equation}
    s_{1} = -\frac{\tau^2}{2k}.
\end{equation}
In the original temporal scaling, the interface position and speed are
\begin{equation}
    s = \alpha \gamma t - \frac{\alpha^2 \gamma^3}{2k}t^2 + \mathcal{O}(\gamma^5) \quad \text{and} \quad \dot{s} = \alpha \gamma - \frac{\alpha^2 \gamma^3}{k}t + \mathcal{O}(\gamma^5),
\end{equation}
which are identical to \eqref{eqn:interface small alpha small gamma} in Case Ia, which requires $\alpha \ll 1$ and $\gamma \ll 1$ in contrast to Case III which requires $\alpha \gamma \ll 1$ and $\alpha \gg 1$. 
The two cases are characterised by a small kinetic transport rate. The kinetically limited behaviour can be seen for large supercooling $\alpha$, provided $\gamma$ is small enough, related to $\alpha$. 
The metrics for Case III are not provided here, since they are equivalent to that of Case Ia.

Another interesting similarity, is that the leading order solution of the interface quantities in Cases II and III, are both linear and have the same prefactor, but differ greatly at first order. This is a consequence of the regimes remaining close to the supercooled
temperature, since $T_{\mathrm{I}} \approx -1$, such that $s \sim \alpha \gamma t$. Case III has a correction which is quadratic in time, while the correction of Case II is linear and therefore offsets the prefactor of $\alpha \gamma$ and these differ because of how the conduction timescale compares to the timescale of the case. The timescale in Case II is very short compared to the conduction timescale, and latent heat cannot be conducted quick enough. 
However, in Case III the latent heat is conducted away, and consequently the interface temperature rises as the solidification process occurs.

\section{Of Energy, Power and Time: Validation Across the Entire Parameter Space} \label{sec:metrics}
\begin{figure}[htbp]
    \centering
    \includegraphics[width=\textwidth]{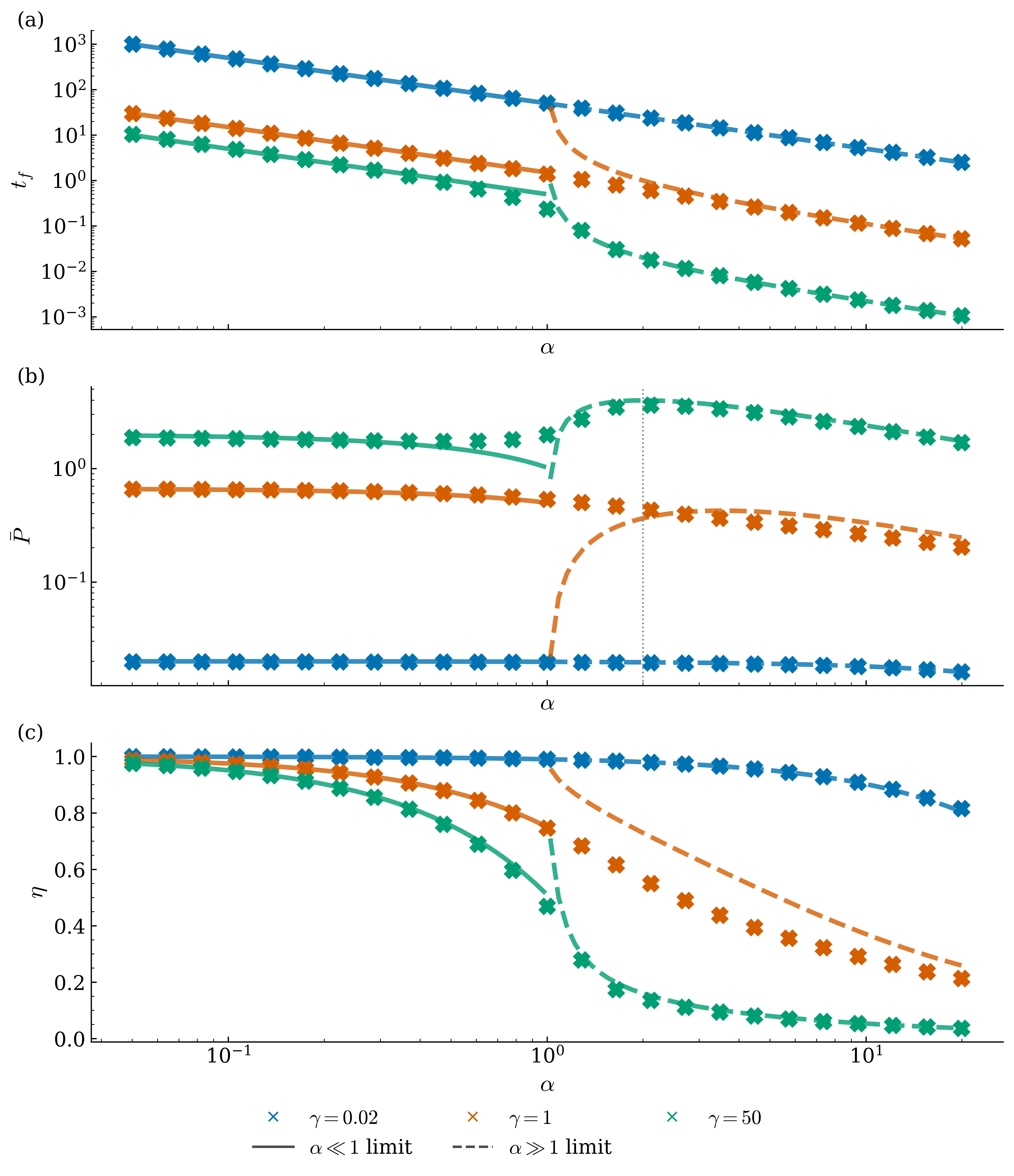} 
    \caption{The freezing time (a), average power output (b) and efficiency (c) against asymptotic values of $\alpha$. The numerically obtained values are given 
    by the crosses, and the different colours correspond to varying values of $\gamma$; the asymptotic results for $\alpha \ll 1$ and $\alpha \gg 1$, are given by the solid 
    and dashed coloured lines respectively. Each data point uses $k=1$. The dashed black line is $\alpha^{*} = 2$ in (b). }
    \label{fig:metrics}
\end{figure}
In section \ref{sec:asymptotic analysis}, we analysed the dynamic behaviour of our system, and consequently derived useful metrics, which are the time to freeze, average power output
and efficiency, across different asymptotic regimes of our parameters $\alpha$ and $\gamma$. For the ease of reference, all the metrics, together with their respective domains of validity and 
leading order approximations are summarised in \Cref{tab:metrics}, and mapped consistently onto the case diagram in \Cref{fig:phase_diagram}; in \Cref{fig:metrics} we plot 
all the aforementioned metrics, for various values of $\alpha$ and $\gamma$.
\begin{table}[htbp]
    \centering
    \caption{Functional forms of the freezing time, average power output and efficiency, across the entire parameter space as split by \Cref{fig:phase_diagram}.}
    \begin{tabular*}{\textwidth}{@{\extracolsep{\fill}} l l l l l l @{}}
         \toprule
         Case & Description &$t_f$ & $\bar{P}$ & $\eta$\\
         \midrule
            I & $\alpha \ll 1, \gamma \sim \mathcal{O}(1)$ & $\dfrac{1}{\alpha}\left(\dfrac{1}{2k} + \dfrac{1}{\gamma}\right)$& $\dfrac{2k\gamma}{2k + \gamma} $& $1- \dfrac{\alpha \gamma}{2(\gamma + k)}$ \\
            Ia/III & $ \gamma \ll 1, \alpha \gamma \ll 1 $&$\dfrac{1}{\alpha \gamma}$& $\gamma$& $1-\dfrac{\alpha \gamma}{2k}$&\\
            Ib &$\alpha \ll 1, \gamma \gg 1 $&$\dfrac{1}{2\alpha k}$& $2k- \alpha k$& $1-\dfrac{\alpha}{2}$&\\
            II & $ \alpha \gg 1,\alpha \gamma \gg 1$& $\dfrac{1}{\gamma(\alpha -1)}$& $\left(\dfrac{\alpha -1}{\alpha^2 }\right)^{\frac{1}{2}} \left(\dfrac{4k \gamma}{\pi}\right)^\frac{1}{2}$& $\left(\dfrac{4k}{\pi \gamma (\alpha -1)} \right)^{\frac{1}{2}}$\\
         \bottomrule
    \end{tabular*}
    \label{tab:metrics}
\end{table}
The analytical results for the freezing time, show excellent agreement with the numerical values of \Cref{fig:metrics}\textcolor{blue}{a}, and shows the similarity between 
Cases Ia and III, which holds as long as $\alpha \gamma \ll 1$, and $\gamma \ll 1$. The kinetic freezing rate is the limiting behaviour, and therefore the freezing process
takes the longest of all the Cases, since the mechanism to raise the system from the initially supercooled temperature is too weak. However, the more supercooled system ($\alpha \gg 1$) fully freezes \emph{faster}
than a system which is closer to the equilibrium melting temperature, for the same kinetic freezing rate, because there is a higher temperature gradient. Trivially, as the kinetic freezing rate gets stronger, the system tends to freeze faster, but
it depends on the amount of supercooling. For strong enough kinetic effects, around $\alpha \sim \mathcal{O}(1)$, the system's behaviour rapidly changes, and near this region for $\alpha >1$, the $\mathcal{O}(1/\alpha)$ corrective terms capture some of 
these effects. But then as $\alpha$ increases, the corrective term to the freezing time becomes less significant. Therefore for large enough $\alpha$, the freezing time of Case II approaches Case III, which can be clearly seen from the freezing time in \Cref{tab:metrics}.

However, the same cannot be said for the other metrics, where the dominant behaviour of Cases II and III are quite different. As we have shown in Section~\ref{sec: large alpha, large gamma relative}, the average power 
of Case III has a maxima $\alpha^{*} = 2$, with a larger power output, than Case Ib, which is counterintuitive. For some large fixed kinetic freezing rate, as the supercooling increases from a very small value, the power output stays roughly the same initially, which is dictated
by the ratio of solid and liquid thermal conductivities; then when the supercooling reaches a value such that the latent heat and specific heat of the system are roughly the same, it starts rising until the that ratio is exactly 2. As the supercooling increases, the average power then decreases
as the inverse square root of $\alpha$. The maximum exists, because the rate at which the freezing time changes, is different compared the rate at which the extracted energy changes with respect to $\alpha$.

The dominant behaviour in the power varies greatly across the parameter regimes. For small undercooling and large kinetic freezing rate, the power saturates at $2k$, and is weakly dependent on $\alpha$. In this case, the dependence on $\gamma$ comes in as a correction as $1/\gamma$, while for 
very large supercooling, the dominant behaviour goes as the square root of $\gamma/ \alpha$. On the other hand, the very weak kinetic freezing rate case, goes as $\gamma$, so the weaker the kinetics, the smaller the average power output, which is consistent with the fact that the freezing time increases.

Across the various regimes, the thermal conductivity ratio $k$, plays an important role, and when $k$ is large enough, there is no longer a peak in the power output for strong kinetic freezing rates. The peak can be found at $\alpha^{*} = 2$, and therefore there is a $k$ such that 
\begin{equation}
    2k \ge \frac{1}{2} \left(\frac{4k \gamma}{\pi}\right)^{\frac{1}{2}}, 
\end{equation}
where we have used the power outputs of Cases Ib and II respectively, without the first order correction in the former, leading to 
\begin{equation}
    k \ge \frac{\gamma}{4 \pi}.
\end{equation}
Under this condition, the peak of Case II does not exist, and the average power for strong kinetic freezing rates, monotonically decreases with  $\alpha$.

\Cref{fig:metrics}\textcolor{blue}{c}, shows that the most efficient regime is when the kinetic freezing rate is very weak. For $\gamma = 0.02$, the blue curve is close to 1, for practically all values of $\alpha$ in our plot. 
As the kinetic freezing rate increases, the efficiency decreases. For small undercoolings this difference is very insignificant, but becomes substantial as undercooling increases. As we have discussed in \Cref{sec:small alpha}, 
when the kinetic freezing rate is low, the interface does not reach the equilibrium melting temperature, meaning that the end state of this regime is physically closer to that of the reference energy state in the efficiency definition \eqref{eqn:efficiency definition}; 
the offset from perfect efficiency, is proportional to $\gamma$. Case III is the least efficient, because the majority of stored energy is released after the solidification has taken place. $t_f \ll 1$, and compared to the conduction timescale $\mathcal{O}(1/k)$, the 
useful energy extracted is very small at the end of the solidification. This is in contrast to all the other cases, where the freezing time is much larger compared to the conduction timescale, where very little of useful energy is extracted during the relaxation.
\section{Conclusion} \label{sec:Conclusion}
We analysed a kinetically undercooled Stefan Problem of a finite size, with a fixed temperature boundary condition on one side, and a zero-flux condition on the other.
By identifying two key parameters, $\alpha$ and $\gamma$ which are related to the system supercooling and material freezing rates, we found asymptotic solutions in five regimes 
(\Cref{fig:phase_diagram}), and found excellent agreement with the numerical solutions. We derived various dynamic quantities, including temperature profiles, interface 
positions and speeds. After the numerical verification, we computed several metrics which are the freezing time, average power output and efficiency.

We have shown that when the system undercooling is small, the efficiency is always very close to 1. This means that provided that the supercooling is small enough, 
practically all the available energy will be extracted, with a very weak dependence on the kinetic freezing rate $\gamma$; this is the most physically relevant regime.
However, the useful average power of the discharge process is heavily sensitive to the kinetic freezing rate. When the undercooling and the kinetic freezing rate are small (Case Ia), the average power
is proportional to the kinetic freezing rate. On the other hand when the kinetic freezing rate is high, the average power plateaus at $2k$. However, we have found that the average power is non-monotonic with undercooling, and a maxima exists when the ratio of sensible to latent heat is exactly two ($\alpha^{*} = 2$), but this regime is typically not practical.
This offers an interesting trade-off between useful extracted energy, and the rate at which it is extracted.

We have also shown, that our asymptotic analysis is valid on a finite domain, which for Case III in \Cref{fig:phase_diagram} allows a method of images-type solution, in the late time regime. 
This is characterised by the reflection and superposition of the known travelling wave solution \cite{kyselicaRecalescenceDynamicsSolidification2020,fontOnedimensionalSolidificationSupercooled2013} around the point $x=1$.
However, this late time behaviour is primarily of mathematical interest, because it has no leading order effect on any of the metrics.

As can be seen from \Cref{tab:dimensionless parameters}, Cases I and Ib are the most physically relevant, which have short freezing times, high power output and good efficiencies (\Cref{fig:metrics}). Since
supercooling heavily disrupts the discharge cycle of LHTES devices, materials which are able to provide a steady power output over a relatively long timescale are preferred, while maintaining good efficiency and energy output. Case Ib systems prioritise high power outputs, while 
Case I systems prioritise higher efficiencies. However, in Case Ib systems a large power output is released over a short timescale, whilst the system experiences recalescence, and then for the majority of the discharge retains a small power output which is typically undesirable.
$\gamma$ linearly depends on the system lengthscale, $H$,  meaning that some of the metrics may be tuned to the system geometry. Reducing $H$ corresponds to maximising efficiency and reducing the power output spike. 

However, there are still many questions that remain open. We assume at $x=0$, that the temperature is fixed at the undercooling temperature, meaning 
that power is an output of our model, where in practice it is the opposite; the power is a model input and the interaction between the PCM inside the system domain and the heat transfer fluid outside
dictate the temperature at that boundary \cite{brosaplanellaSimpleModelLatent2025,degraciaNumericalSimulationPCM2017,choureReviewHeatTransfer2023}. Under realistic operating conditions during the discharge, 
the PCM nucleates at an unprescribed position and temperature, which is in stark contrast in this model. Additionally, our model assumes a 1D planar interface, but in higher dimensions the dynamics can be affected 
by dendritic growth \cite{davisTheorySolidification2001a,PerspectivesFluidDynamics2000,langer_instabilities_1980}, which impacts the metrics. Finally, natural advection may be an important factor \cite{fontMathematicalModelNanoparticle2015,myersStefanProblemVariable2020,mallyaBuoyancydrivenMeltingSolidification2021}.
Nevertheless, this minimal model provides fundamental insight into how kinetic undercooling affects several important metrics in LHTES.

\backhead{Acknowledgements}
MAD acknowledges the computing resources supplied by the University of Warwick Scientific Computing Research Technology Platform (SCRTP). The authors used Claude (Anthropic) 
for assistance with \LaTeX{} formatting, plotting code and proofreading; all scientific content, results and interpretation are the authors' own.
\backhead{Funding statement}
MAD is supported by a PhD studentship funded by the Engineering and Physical Sciences Research Council (EPSRC) for the University of Warwick Centre for Doctoral Training in Modelling of Heterogeneous Systems (HetSys), grant EP/Y035429/1.
\backhead{Competing interests}
The authors declare none.
\backhead{Data availability statement}
The code used to generate the numerical results in this paper will be made publicly available upon publication.
\printbibliography[title = {References}]

\appendix
\crefalias{section}{appendix}
\section{Numerical Details} \label{app:numerical detiails}

We discretise the spatial domains only, such that 
\begin{equation}
    \begin{aligned}
        y_i = i\Delta y,\qquad i = 0,..,N^s,\\
        z_j = j\Delta z, \qquad j = 0,...,N^{\mathrm{l}},
    \end{aligned}
\end{equation}
with 
\begin{equation}
    \mathbf{T}^{s}(t) = \begin{bmatrix}T^{s,1}(t) \\ \vdots \\ T^{s,N^s-1}(t) \end{bmatrix}, \qquad
     \mathbf{T}^{l}(t) = \begin{bmatrix}T^{l,1}(t) \\ \vdots \\ T^{l,N^{\mathrm{l}}-1}(t) \end{bmatrix},
\end{equation}
which results in a system of $N^s + N^{\mathrm{l}}-1$ coupled equations. This can be written as  
\begin{equation}
    \begin{aligned}
        \frac{d \mathbf{T}^s}{dt} &= \mathbf{F}^s(\mathbf{T}^s,s,\dot{s}) \\
        \frac{d \mathbf{T}^{\mathrm{l}}}{dt} &= \mathbf{F}^{\mathrm{l}}(\mathbf{T}^{\mathrm{l}},s,\dot{s}) \\
        \frac{d s}{dt} &= K(\mathbf{T}^s,\mathbf{T}^{\mathrm{l}},s),
    \end{aligned}
\end{equation}
or such that 
\begin{equation}
    \frac{d \mathbf{u}}{dt} = \mathbf{F}(\mathbf{u}), \qquad \mathbf{u} = \begin{bmatrix}
    \mathbf{T}^s \\ \mathbf{T}^{\mathrm{l}} \\ s
    \end{bmatrix}.
\end{equation}
The functions $\mathbf{F}^s$ and $\mathbf{F}^{l}$, are determined by the form of spatial discretisation, which in our case is a 2nd-order central finite difference approximation. However, discretising the spatial derivatives at the interface will always give something of the form 
\begin{equation}
    \left.\frac{\partial T}{\partial x} \right|_{x=s} \approx J(\mathbf{T}) + aT_{\mathrm{I}},
\end{equation}
where $J$ is a function determined from the discretisation, containing points near the interface, and $a$ is constant. Substituting the kinetic condition into \eqref{eqn:numerical stefan} and rearranging yields a quadratic equation for $T_{\mathrm{I}}$
\begin{equation}
\alpha \gamma(1-c)T_{\mathrm{I}}^2 + T_{\mathrm{I}} \left( \gamma + \frac{a^sk}{s} + \frac{a^{\mathrm{l}}}{1-s}\right)-\frac{k J^s(\mathbf{T}^s)}{s}  -\frac{J^{\mathrm{l}}(\mathbf{T}^{\mathrm{l}})}{1-s}= 0.
\end{equation}
Therefore, it is clear that the interface temperature is directly a function of $\mathbf{T}^s,\mathbf{T}^{\mathrm{l}}$ and s, which has an explicit solution, and from the kinetic condition in \eqref{eqn:interface conditions} 
the function $K$ can be easily determined. For this discretisation, we use a 3-point one-sided stencil for numerical stability. 

\begin{figure}[h!]
    \includegraphics[width=1.0\linewidth]{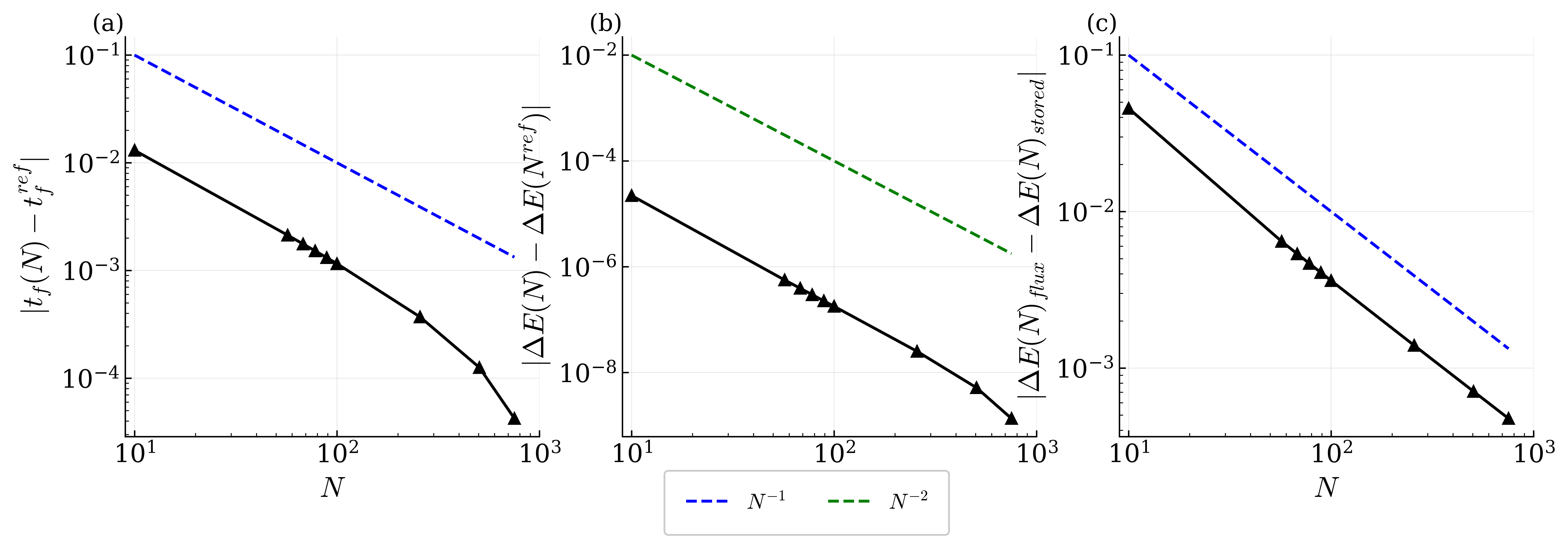}
    \caption{Convergence of (a) the freezing time $t_f(N)$, (b) the change in energy computed by equation \eqref{eqn: final - initial energy}, (c) the difference in the change of energy by computing both sides of equation \eqref{eqn:Dimensionless energy equation}, with respect to the spatial resolution of each phase $N$. A mesh using $N=1000$ was treated as the reference solution in each case. $\mathcal{O}(N^{-1})$ (blue dashed line) and $\mathcal{O}(N^{-2})$ (green dashed line) convergence is shown for comparison.}
    \label{fig:convergence}
\end{figure}

We also provide the verification of our numerical model in Figure \ref{fig:convergence}. Figures \ref{fig:convergence}\textcolor{blue}{a} and \ref{fig:convergence}\textcolor{blue}{b} show the convergence of the freezing time \eqref{eqn:freezing time definition} and energy difference  \eqref{eqn: final - initial energy} with error measured relative to a reference solution computed at $N=1000$, and each shows approximately $\mathcal{O}(N^{-1})$ and $\mathcal{O}(N^{-2})$ convergence, respectively. Both show a deviation from their respective convergence rule close to the reference solution.
Meanwhile, Figure \ref{fig:convergence}\textcolor{blue}{c} shows the convergence of the difference between both sides of equation \eqref{eqn:Dimensionless energy equation}, with increasing spatial resolution.
Clearly, the energy is conserved in the system and with more grid points, the discrepancy between the two sides decreases.

\section{Case II: Average Power} \label{app:large alpha relative large gamma power}
We present the derivation of a higher order derivation for the average power for Case II. From \eqref{eqn: final - initial energy}, \eqref{eqn:Average Power definition} and \eqref{eqn:alpha large, gamma relative large temperature}, the average power may be written as 
\begin{equation}
    \begin{aligned}
        \bar{P} &= \frac{1}{t_f} \left[-1 + \frac{1}{\alpha} - \int_{0}^{1} -1 + \frac{1}{\alpha} \erf \left(\frac{x}{\sqrt{4kt_f}}\right) \mathrm{d}x\right]\\
                & = \frac{1}{\alpha t_f} \left[ 1 - \int_{0}^{1}  \erf \left(\frac{x}{\sqrt{4kt_f}}\right) \mathrm{d}x\right],
    \end{aligned}
\end{equation}
where $t_f$ is given by \eqref{eqn:freezing time large alpha}. Evaluating the integral, results in 
\begin{equation}
    \bar{P} = \frac{1}{\alpha t_f} \erfc \left( \frac{1}{\sqrt{4kt_f}}\right) +   \frac{1}{\alpha}\sqrt{\frac{4k}{\pi t_f}}\left[1-  \exp\left( -\frac{1}{4kt_f}\right)\right].
\end{equation}
This case requires $\alpha \gg 1$ and $\alpha \gamma \gg 1$, meaning that $t_f \ll 1$. In this limit, the error function and exponential terms are exponentially small, meaning that the dominant behaviour is given by 
\begin{equation}
    \bar{P} = \frac{1}{\alpha} \sqrt{\frac{4k}{\pi t_f}},
\end{equation}
which matches \eqref{eqn: average power large alpha, large gamma relative} exactly.
\end{document}

%% file: figures/stefan_domain.tex
\usetikzlibrary{arrows.meta}

\definecolor{navy}{HTML}{1B2A4A}
\definecolor{solidfill}{HTML}{C3CBDE}   
\definecolor{liquidfill}{HTML}{879bc8}  
\definecolor{curvecol}{HTML}{1B2A4A}    

\begin{tikzpicture}[
    >=Latex,
    every node/.style={font=\small},
    scale=1.5
]

\def\xZero{0}     
\def\xInt{0.6}       
\def\xH{2}         
\def\yBot{0}
\def\yTop{3}

\def\yTzero{0}   
\def\yTm{3.0}       
\def\yTI{2.5}        
\def\yTH{1.0}        

\draw[->, thin, navy] (\xZero,\yBot) -- (\xH+0.5,\yBot) node[right] {$x$};
\draw[->, thin, navy] (\xZero,\yBot) -- (\xZero,\yTop+0.5) node[above] {$T$};

\fill[solidfill]  (\xZero,\yBot) rectangle (\xInt,\yTop);
\fill[liquidfill] (\xInt,\yBot)  rectangle (\xH,\yTop);

\node[navy] at ({(\xZero+\xInt)/2},{\yTop-0.6}) {Solid};
\node[navy] at ({(\xInt+\xH)/2},{\yTop-0.6}) {Liquid};

\draw[thin, navy] (\xZero,\yTop) -- (\xH,\yTop);
\draw[thin, navy] (\xZero,\yBot) -- (\xZero,\yTop);
\draw[thick, navy] (\xInt,\yBot)  -- (\xInt,\yTop);   
\draw[thin, navy] (\xH,\yBot)    -- (\xH,\yTop);
\draw[thin, navy] (\xZero,\yTzero) -- (\xH,\yTzero);
 
\draw[thick, curvecol] (\xZero,\yTzero) -- (\xInt,\yTI);
\draw[thick, curvecol, dashed]
    (\xInt,\yTI) .. controls ({\xH-0.7},{\yTH+0.15}) .. (\xH,\yTH);

\draw[navy] (\xZero-0.15,\yTm) -- (\xZero,\yTm);
\node[navy, left] at (\xZero-0.08,\yTm) {$T_\mathrm{m}$};

\draw[navy] (\xZero-0.15,\yTI) -- (\xZero,\yTI);
\node[navy, left] at (\xZero-0.15,\yTI) {$T_\mathrm{I}$};

\draw[navy] (\xZero-0.15,\yTzero) -- (\xZero,\yTzero);
\node[navy, left] at (\xZero-0.15,\yTzero) {$T_0$};

\draw[navy] (\xH,\yTH) -- (\xH+0.15,\yTH);
\node[navy, right] at (\xH+0.15,\yTH) {$\pdv{T}{x}=0$};

\node[navy, below] at (\xZero,\yBot-0.03) {$0$};
\node[navy, below] at (\xInt,\yBot)  {$s\left(t\right)$};
\node[navy, below] at (\xH,\yBot-0.01)    {$H$};

\node[navy, rotate=90] at (\xZero-0.8,{(\yBot+\yTop)/2}) {Isothermal boundary};
\node[navy, rotate=-90] at (\xH+1.1,{(\yBot+\yTop)/2}) {Insulated boundary};

\end{tikzpicture}

%% file: figures/phase_diagram.tex
 
\definecolor{navy}{HTML}{1B2A4A}
\definecolor{navylight}{HTML}{7A88A6}
\definecolor{shade1}{HTML}{DCE2EC}   
\definecolor{shade2}{HTML}{C3CBDE}   
\definecolor{shade3}{HTML}{A9B4CE}   
\definecolor{shade4}{HTML}{6E7CA0}   
\definecolor{shade5}{HTML}{516696}

\begin{tikzpicture}[
    >=Latex,
    every node/.style={font=\small},
    axis/.style={thick, navy, -{Latex[length=2.5mm]}},
    boundary/.style={thick, black, dashed},
    regime/.style={navy, font=\small, align=center},
    scale = 1.5
]
 
\def\xmin{-2}
\def\xmax{2}
\def\ymin{-2}
\def\ymax{2}
 
\def\xA{-1}   
\def\xB{1}    
\def\xmid{0}

\def\yLo{-0.5}  
\def\yHi{0.5}   

\def\xC{-0.25}
 
\fill[shade1] (\xmin,\ymin) rectangle (\xA,\yLo);
\fill[shade2] (\xA,\ymin)   rectangle (\xB,\yLo);
\fill[shade3] (\xB,\ymin)   rectangle (\xmax,\yLo);


\fill[shade4] (\xmin,\yHi) -- (\xC,\yHi) -- (\xA,\ymax) -- (\xmin,\ymax) -- cycle;  
\fill[shade5] (\xC,\yHi) -- (\xmax,\yHi) -- (\xmax,\ymax) -- (\xA,\ymax) -- cycle;  

\draw[boundary] (\xA,\ymin) -- (\xA,\yLo);
\draw[boundary] (\xB,\ymin) -- (\xB,\yLo);
\draw[boundary] (\xmin,\yLo) -- (\xmax,\yLo);
\draw[boundary] (\xmin,\yHi) -- (\xmax,\yHi);
\draw[boundary] (\xA,\ymax) -- (\xC,\yHi)
    node[pos=0.5, sloped, above, font=\small, text=black] {$\alpha\gamma=1$};

\draw[axis] (\xmin,\ymin) -- (\xmax,\ymin) node[right, navy] {$\gamma$};
\draw[axis] (\xmin,\ymin) -- (\xmin,\ymax) node[above, navy] {$\alpha$};
 
\foreach \e in {-2,0,2}{
    \draw (\e,\ymin) -- ++(0,-2pt);
    \ifnum\e=0
        \node[below, navy] at (\e,\ymin) {$1$};
    \else
        \node[below, navy] at (\e,\ymin) {$10^{\e}$};
    \fi
}
\foreach \e in {-2,0,2}{
    \draw (\xmin,\e) -- ++(-2pt,0);
    \ifnum\e=0
        \node[left, navy] at (\xmin,\e) {$1$};
    \else
        \node[left, navy] at (\xmin,\e) {$10^{\e}$};
    \fi
}
 
\node[regime] at ({(\xmin+\xA)/2},{(\ymin+\yLo)/2}) {Ia};
\node[regime] at ({(\xA+\xB)/2},{(\ymin+\yLo)/2}) {I};
\node[regime] at ({(\xB+\xmax)/2},{(\ymin+\yLo)/2}) {Ib};
\node[regime] at ({\xB},{(\yHi+\ymax)/2}) {II \\ $\gamma \gg 1/\alpha$};
\node[regime] at ({-1.3},{(\yHi+\ymax)/2}) {III \\ $\gamma \ll 1/\alpha$};
\node[regime] at ({(\xmin+\xmax)/2},{(\yLo+\yHi)/2}) {$\alpha = \mathcal{O}(1)$};
 
 
\end{tikzpicture}